\documentclass[prd,preprint,floatfix,nofootinbib,preprintnumbers,superscriptaddress,showkeys]{revtex4} 
\pdfoutput=1
\usepackage[caption=false]{subfig}
\usepackage{amsmath}
\usepackage{amsfonts}
\usepackage{amssymb}
\usepackage{float}
\usepackage{color}
\usepackage{graphicx}
\usepackage{graphics}
\usepackage{hyperref}
\usepackage{adjustbox,array}
\usepackage{enumitem} 
\hypersetup{}
\usepackage[utf8x]{inputenc} 
\usepackage{multirow}
\usepackage[normalem]{ulem}
\usepackage{booktabs}
\usepackage{mathrsfs}
\usepackage{diagbox}
\usepackage[english]{babel}
\usepackage[autostyle]{csquotes}
\usepackage[normalem]{ulem}
\usepackage{xspace}
\usepackage{bm}
\usepackage{xcolor}

\graphicspath{{./figures/}}

\definecolor{rosso}{cmyk}{0,1,1,0.4}
\definecolor{rossos}{cmyk}{0,1,1,0.55}
\definecolor{rossoc}{cmyk}{0,1,1,0.2}
\definecolor{blu}{cmyk}{1,1,0,0.3}
\definecolor{blus}{cmyk}{1,1,0,0.6}
\definecolor{bluc}{cmyk}{1,1,0,0.1}
\definecolor{verde}{cmyk}{0.92,0,0.59,0.25}
\definecolor{verdec}{cmyk}{0.92,0,0.59,0.15}
\definecolor{verdes}{cmyk}{0.92,0,0.59,0.4}

\AtBeginDocument{
\heavyrulewidth=.08em
\lightrulewidth=.05em
\cmidrulewidth=.03em
\belowrulesep=.65ex
\belowbottomsep=0pt
\aboverulesep=.4ex
\abovetopsep=0pt
\cmidrulesep=\doublerulesep
\cmidrulekern=.5em
\defaultaddspace=.5em
}

\hypersetup{
 colorlinks=true,
 linkcolor=verdec,
 urlcolor=verdec,
 citecolor=verdec
}

\newcommand{\beq}{\begin{equation}}
\newcommand{\eeq}{\end{equation}}
\newcommand{\bea}{\begin{eqnarray}}
\newcommand{\eea}{\end{eqnarray}}
\newcommand{\barr}{\begin{array}}
\newcommand{\earr}{\end{array}}
\newcommand{\bc}{\begin{center}}
\newcommand{\ec}{\end{center}}
\newcommand{\bit}{\begin{itemize}}
\newcommand{\eit}{\end{itemize}}
\newcommand{\ben}{\begin{enumerate}}
\newcommand{\een}{\end{enumerate}}

\newcommand{\mch}{M_{H^\pm}}

\newcommand{\tb}{t_\beta}

\newcommand{\cw}      {c_{\rm W}}

\newcommand{\xiv}      {\xi_V}

\newcommand{\package}[1]{\textsc{\small #1}}

\definecolor{mint}{rgb}{0.24, 0.71, 0.54}

\newcommand{\code}[1]{\textsc{\small #1}}

\begin{document}

 \title{\color{verdes} Large CP violation and ultraviolet consistency\\
       in the inverted Type-I complex two-Higgs-doublet model}

\author{Dongjoo Kim}
\email{dongjookim.phys@gmail.com}
\affiliation{National Institute for Mathematical Sciences, Daejeon 34047, Republic of Korea} 
\affiliation{Department of Physics, Konkuk University, 120 Neungdong-ro, Gwangjin-gu, Seoul 05029, Republic of Korea} 

\author{Seongbin Park}
\email{seongbin0212@gmail.com}
\affiliation{Department of Physics, Konkuk University, 120 Neungdong-ro, Gwangjin-gu, Seoul 05029, Republic of Korea} 

\author{Jeonghyeon Song}
\email{jeonghyeon.song@gmail.com}
\affiliation{Department of Physics, Konkuk University, 120 Neungdong-ro, Gwangjin-gu, Seoul 05029, Republic of Korea} 

\begin{abstract}
We study CP violation in the Type-I complex two-Higgs-doublet model
with a softly broken $Z_2$ symmetry, focusing on the inverted
scenario, in which the observed $125\,\text{GeV}$ Higgs boson is
identified with $H_2$ or $H_3$ under the mass ordering
$M_{H_1}<M_{H_2}<M_{H_3}$.
Scanning the parameter space under theoretical and experimental
constraints, we find that compatibility with the stringent bound on
the electron electric dipole moment $d_e$ relies on substantial
cancellations among two-loop contributions whose individual
magnitudes can exceed the bound by an order of magnitude.
The current Higgs precision data alone bound the gauge-sector
measure of CP violation to $\xiv\lesssim0.197$, and requiring
$\xiv>0.1$ confines the entire BSM scalar spectrum below about
$185\,\text{GeV}$.
The CP-mixing angle of the $125\,\text{GeV}$ state in the Yukawa
sector is restricted to $|\alpha_f^{h_{125}}|\lesssim8^\circ$.
The CP mixing of the two neutral BSM Higgs bosons $H_n$, by contrast,
remains unsuppressed even arbitrarily close to the alignment limit,
provided they are nearly degenerate.
The most promising probe of this Yukawa-sector CP violation is
gluon fusion production followed by
$H_n\to\tau^+\tau^-$, with
$\sigma\times\text{BR}\simeq0.1$--$1\,\text{pb}$ for
$|\alpha_\tau^{H_n}|\gtrsim40^\circ$.
The two-loop cutoff scale $\Lambda_{\rm c}$ is insensitive to
$\xiv$: points saturating its ceiling still reach the Planck scale,
and $\Lambda_{\rm c}$ is limited instead by the splittings of the
neutral Higgs masses.
Consequently, the maximum attainable cutoff decreases as the
CP-violating invariants $|\operatorname{Im}J_{1,2,30}|$ grow, and
smaller values of $|d_e|$ are associated with lower cutoffs.
Improved sensitivity to $d_e$ therefore also constrains the
ultraviolet validity of the model.
\end{abstract}

\vspace{1cm}
\keywords{CP violation, Beyond the Standard Model, Higgs Precision Data}

\maketitle
\tableofcontents
\flushbottom

\section{Introduction}
\label{sec:intro}

Explaining the baryon asymmetry of the Universe provides a compelling
motivation to search for new sources of CP violation. In the Standard
Model (SM), the phase of the Cabibbo--Kobayashi--Maskawa (CKM)
matrix~\cite{Kobayashi:1973fv} successfully accounts for the observed
CP violation in the quark sector. However, estimates of the baryon
asymmetry generated by CKM CP violation in electroweak baryogenesis
fall many orders of magnitude below the observed
value~\cite{Gavela:1993ts,Gavela:1994dt,Huet:1994jb}.
Extending the Higgs sector provides one of the most economical
ways to introduce new sources of CP violation while retaining
the basic structure of the SM.
Nevertheless, such extensions face two particularly stringent
experimental constraints: the nonobservation of the electron
electric dipole moment (eEDM), with the JILA measurement setting
the upper bound $|d_e|<4.1\times10^{-30}\,e\,\mathrm{cm}$ at
90\% confidence level~\cite{Roussy:2022cmp}, and the increasingly
precise Higgs measurements, which point to SM-like Higgs couplings.
Together, these constraints exclude large regions of the parameter
space of CP-violating Higgs sectors. It is therefore essential to identify the regions of parameter
space that remain consistent with theoretical and experimental
constraints while accommodating sizable CP violation, and to
determine how they can be probed experimentally.

The complex two-Higgs-doublet model (C2HDM) extends the SM
Higgs sector by introducing a second scalar doublet and
accommodates CP violation through complex parameters in the
scalar potential~\cite{Ginzburg:2002wt,Khater:2003wq,ElKaffas:2007rq,Fontes:2017zfn}. These parameters induce
mixing between the neutral CP-even and CP-odd fields,
producing three neutral mass eigenstates $H_1$, $H_2$,
and $H_3$, ordered as $M_{H_1}<M_{H_2}<M_{H_3}$, together
with a charged pair $H^\pm$.
 The neutral states can have both
CP-even and CP-odd Yukawa couplings, and all three can couple
to gauge boson pairs at tree level. In our earlier
work~\cite{Lee:2025nuj}, we investigated the viable parameter space
supporting large CP violation in the normal scenario, where the
observed 125~GeV Higgs boson is the lightest neutral state,
$H_1=h_{125}$.

Here we investigate the inverted scenario, in which $h_{125}$
is one of the two heavier neutral states:
\begin{equation*}
\text{Case~1:}\quad H_2=h_{125},
\qquad
\text{Case~2:}\quad H_3=h_{125}.
\end{equation*}
We analyze these two cases in parallel.
The inverted scenario necessarily contains at least one additional
neutral scalar below 125~GeV, precluding the decoupling limit
of the entire BSM Higgs sector. Furthermore, the constraints from
the oblique parameters $S$, $T$, and $U$, together with perturbative
unitarity, impose stringent upper bounds on the BSM Higgs masses,
resulting in an overall light scalar spectrum.
Compatibility with Higgs precision data must therefore be achieved
through alignment rather than decoupling, making the relation
between alignment and CP violation particularly important.
We concentrate on Type-I, where all fermions couple to a single
scalar doublet. In this Yukawa structure, the charged-Higgs
contributions to flavor observables are suppressed at large
$\tan\beta$, allowing a light charged Higgs boson.
By contrast, Types II and Y face substantially stronger lower
bounds on the charged-Higgs mass from
$b\to s\gamma$~\cite{Haller:2018nnx,Misiak:2020vlo}.
Type-I is therefore particularly suitable for investigating
CP violation in the inverted scenario.

To characterize the parameter space supporting large CP violation
in the two inverted cases, we perform a comprehensive scan subject
to theoretical and experimental constraints. The eEDM provides
the most restrictive constraint. We improve our previous
calculation by including the two-loop kite diagrams~\cite{Altmannshofer:2020shb,Altmannshofer:2025nsl}, which were
omitted in our earlier analysis and appreciably affect the
predicted eEDM, together with the charm-quark Barr--Zee
contribution. Requiring large gauge-sector CP violation,
$\xiv>0.1$, further restricts the already light BSM Higgs
spectrum and narrows the predicted ranges of branching ratios
and production cross sections. In the Yukawa sector, the
CP-mixing angle of the observed Higgs boson is restricted to
$|\alpha_f^{h_{125}}|\lesssim8^\circ$, whereas the two neutral
BSM scalars can exhibit substantial CP mixing. In Case~2,
such mixing can persist even close to Higgs alignment.
These features motivate direct searches for CP violation in
the BSM Higgs sector rather than in the observed Higgs boson
alone. By systematically examining the production cross sections
and decay branching ratios over the viable parameter space
with $\xiv>0.1$, we identify gluon-fusion production of a
neutral BSM Higgs boson followed by its decay into a
$\tau$ lepton pair as a promising channel for probing its
CP structure at the HL-LHC.

Beyond characterizing the large-CPV parameter space and its
collider phenomenology, a central objective of this work is to
establish correlations among physical quantities that probe
different aspects of the model: the eEDM $d_e$, the departure
from Higgs alignment $\delta_{H\text{-align}}$, the gauge-sector
CPV measure $\xiv$, the Yukawa CP-mixing angles $\alpha_f^{H_i}$,
the basis-independent CP-violating invariants
$\operatorname{Im}J_{1,2,30}$~\cite{Lavoura:1994fv,Gunion:2005ja,Grzadkowski:2014ada},
and the ultraviolet cutoff scale $\Lambda_{\rm c}$.
Such correlations are particularly valuable because experimental
progress in one sector can constrain physical quantities in another.

Of particular interest is the connection between low-energy
CP-violating observables and the ultraviolet validity of the model.
We characterize the latter by the cutoff scale $\Lambda_{\rm c}$,
defined as the first scale at which perturbativity, unitarity,
or vacuum stability is violated under renormalization-group
evolution. Whether there is a tension between large CP violation
and a high cutoff scale, and whether low-energy measurements can
provide indirect constraints on $\Lambda_{\rm c}$, are central
questions of the present work.

Our results reveal nontrivial correlations linking low-energy
CP-violating observables, Higgs alignment, and the ultraviolet
cutoff scale.
The smallest $|d_e|$ attainable at a given
$\delta_{H\text{-align}}$ decreases as
$\delta_{H\text{-align}}$ grows, establishing a complementarity
between eEDM and Higgs precision measurements. The Higgs-precision
requirement also imposes an upper bound
$\xiv\lesssim0.197$, while requiring $\xiv>0.1$ confines
the BSM spectrum to the light mass region identified above.
The most consequential correlation, however, involves the
cutoff scale. We find $\Lambda_{\rm c}$ to be largely insensitive
to $\xiv$: parameter points with the maximum allowed
$\xiv$ can still remain theoretically consistent up to the
Planck scale. Instead, the splittings of the neutral Higgs masses play a more
important role in determining $\Lambda_{\rm c}$, since a widely
split spectrum requires larger quartic couplings at the
electroweak scale, which consequently evolve more rapidly under
renormalization-group running.
The invariants
$\operatorname{Im}J_1$ and $\operatorname{Im}J_{30}$,
which incorporate both CP-violating couplings and scalar mass
splittings, consequently exhibit a strong anticorrelation with
the cutoff scale: larger
$|\operatorname{Im}J_{1,30}|$ is associated with lower
$\Lambda_{\rm c}$. We also find that smaller eEDM values are
associated with lower cutoff scales within our viable parameter
space. These results demonstrate that different measures of
CP violation have markedly different implications for the
ultraviolet validity of the model, and establish connections
between precision Higgs measurements, low-energy CP tests,
and the high-scale consistency of the C2HDM.

The paper is organized as follows.
In Sec.~\ref{sec:model}, we introduce the Type-I C2HDM in the
inverted scenario, specify the mixing and coupling conventions,
and define the CPV measures. We also identify the CP-conserving
limits and derive the conditions for exact Higgs alignment.
Section~\ref{sec:scan} describes the parameter scan and the
theoretical and experimental constraints.
In Sec.~\ref{sec:edm}, we analyze the two-loop eEDM
contributions and their relation to Higgs alignment.
Section~\ref{sec:largeCPV} characterizes the parameter space
with large gauge-sector CP violation.
We investigate the Yukawa CP-mixing angles in
Sec.~\ref{sec:yukawa} and the collider phenomenology of the
BSM scalars at the 14 TeV HL-LHC in Sec.~\ref{sec:collider}.
In Sec.~\ref{sec:cutoff}, we determine the cutoff scales and
examine their correlations with the scalar spectrum,
CP-violating invariants, and eEDM.
We conclude in Sec.~\ref{sec:conclusions}.

\section{C2HDM and measures of \texorpdfstring{CP}{CP} violation}
\label{sec:model}

\subsection{Model setup and the inverted scenario}
\label{subsec:setup}

The 2HDM extends the SM scalar sector by introducing two complex
$SU(2)_L$ doublets, $\Phi_1$ and $\Phi_2$, each carrying hypercharge
$Y=1/2$ in the convention $Q=T_3+Y$~\cite{Branco:2011iw}. We work in
a basis in which their vacuum expectation values (VEVs) are real and
parametrize the doublets as
\beq
\label{eq-phi12}
\Phi_1 =
\left(
\begin{array}{c}
\phi_1^+ \\
\dfrac{v_1+\rho_1+i\eta_1}{\sqrt{2}}
\end{array}
\right),
\qquad
\Phi_2 =
\left(
\begin{array}{c}
\phi_2^+ \\
\dfrac{v_2+\rho_2+i\eta_2}{\sqrt{2}}
\end{array}
\right),
\eeq
where
\beq
v=\sqrt{v_1^2+v_2^2}\simeq246~\text{GeV},
\qquad
\tb\equiv\frac{v_2}{v_1}=\tan\beta.
\eeq
Throughout this work, we use the shorthand
$s_x\equiv\sin x$, $c_x\equiv\cos x$, and $t_x\equiv\tan x$.

Tree-level flavor-changing neutral currents can be avoided either by
imposing natural flavor conservation through a discrete $Z_2$
symmetry~\cite{Glashow:1976nt,Paschos:1976ay} or by aligning the
Yukawa matrices in flavor space~\cite{Manohar:2006ga,Pich:2009sp}.
We adopt the former mechanism. Specifically, the scalar potential
is required to respect a $Z_2$ symmetry under which
$\Phi_1\to\Phi_1$ and $\Phi_2\to-\Phi_2$, while the corresponding
symmetry assignments in the Yukawa sector ensure natural flavor
conservation. We allow this symmetry to be softly broken in the
scalar potential by the $m_{12}^2$ term. The most general
renormalizable scalar potential with this softly broken $Z_2$
symmetry is
\begin{equation}
\label{eq-potential}
\begin{aligned}
V_\Phi(\Phi_1,\Phi_2)={}&
m_{11}^2\Phi_1^\dagger\Phi_1
+m_{22}^2\Phi_2^\dagger\Phi_2
-\left(m_{12}^2\Phi_1^\dagger\Phi_2+\text{h.c.}\right)
\\
&+\frac{1}{2}\lambda_1(\Phi_1^\dagger\Phi_1)^2
+\frac{1}{2}\lambda_2(\Phi_2^\dagger\Phi_2)^2
+\lambda_3(\Phi_1^\dagger\Phi_1)(\Phi_2^\dagger\Phi_2)
\\
&+\lambda_4(\Phi_1^\dagger\Phi_2)(\Phi_2^\dagger\Phi_1)
+\frac{1}{2}
\left[
\lambda_5(\Phi_1^\dagger\Phi_2)^2+\text{h.c.}
\right].
\end{aligned}
\end{equation}
Hermiticity of the potential requires $m_{11}^2$, $m_{22}^2$, and
$\lambda_{1,2,3,4}$ to be real, whereas $m_{12}^2$ and $\lambda_5$
may be complex. One of the minimization conditions,
\beq
\label{eq-mincond3}
2\operatorname{Im}(m_{12}^2)
=
v_1v_2\operatorname{Im}(\lambda_5),
\eeq
relates their imaginary parts, leaving a single independent
CP-violating phase. Explicit CP violation occurs when the phases of
$m_{12}^2$ and $\lambda_5$ cannot be simultaneously removed by a
rephasing of the doublets~\cite{Ginzburg:2002wt}. 
The corresponding
rephasing-invariant phase is defined as
\beq
\label{eq-phi-CP}
\phi_{\rm CP}
\equiv
\arg\!\left[
\lambda_5\left(m_{12}^{2*}\right)^2
\right].
\eeq
The condition for explicit CP violation is
\beq
\phi_{\rm CP}\not\equiv0\pmod{\pi}.
\eeq

The neutral Goldstone boson $G^0$ and the orthogonal CP-odd field
$I_2$ are defined by
\beq
\label{eq-G0-I2}
\left(
\begin{array}{c}
G^0\\
I_2
\end{array}
\right)
=
\left(
\begin{array}{cc}
c_\beta & s_\beta\\
-s_\beta & c_\beta
\end{array}
\right)
\left(
\begin{array}{c}
\eta_1\\
\eta_2
\end{array}
\right).
\eeq
The three neutral mass eigenstates $H_i$, ordered as
\beq
M_{H_1}<M_{H_2}<M_{H_3},
\eeq
arise from the mixing of the two CP-even fields $\rho_{1,2}$ with the
CP-odd field $I_2$:
\beq
\label{eq-matrix-R}
\left(
\begin{array}{c}
H_1\\
H_2\\
H_3
\end{array}
\right)
=
\mathbf{R}
\left(
\begin{array}{c}
\rho_1\\
\rho_2\\
I_2
\end{array}
\right),
\eeq
where the orthogonal mixing matrix $\mathbf{R}$ is parametrized by
three angles $\alpha_{1,2,3}$ as
\begin{align}
\label{eq-R}
\mathbf{R}
&=
\begin{pmatrix}
1 & 0 & 0\\
0 & c_{\alpha_3} & s_{\alpha_3}\\
0 & -s_{\alpha_3} & c_{\alpha_3}
\end{pmatrix}
\begin{pmatrix}
c_{\alpha_2} & 0 & s_{\alpha_2}\\
0 & 1 & 0\\
-s_{\alpha_2} & 0 & c_{\alpha_2}
\end{pmatrix}
\begin{pmatrix}
c_{\alpha_1} & s_{\alpha_1} & 0\\
-s_{\alpha_1} & c_{\alpha_1} & 0\\
0 & 0 & 1
\end{pmatrix}
\nonumber\\
&=
{\setlength{\arraycolsep}{7pt}
\begin{pmatrix}
c_{\alpha_1}c_{\alpha_2}
&
s_{\alpha_1}c_{\alpha_2}
&
s_{\alpha_2}
\\
-c_{\alpha_1}s_{\alpha_2}s_{\alpha_3}
-s_{\alpha_1}c_{\alpha_3}
&
c_{\alpha_1}c_{\alpha_3}
-s_{\alpha_1}s_{\alpha_2}s_{\alpha_3}
&
c_{\alpha_2}s_{\alpha_3}
\\
-c_{\alpha_1}s_{\alpha_2}c_{\alpha_3}
+s_{\alpha_1}s_{\alpha_3}
&
-c_{\alpha_1}s_{\alpha_3}
-s_{\alpha_1}s_{\alpha_2}c_{\alpha_3}
&
c_{\alpha_2}c_{\alpha_3}
\end{pmatrix}},
\end{align}
with the angles taken in the range
\beq
-\frac{\pi}{2}\leq\alpha_i\leq\frac{\pi}{2},
\qquad i=1,2,3.
\eeq

These mixing angles, $\tb$, and the neutral-Higgs masses determine
$\operatorname{Im}\lambda_5$~\cite{ElKaffas:2007rq}:
\beq
\label{eq-Imlm5}
\operatorname{Im}\lambda_5
=
-\frac{c_{\alpha_2}}{c_\beta s_\beta v^2}
\Bigg\{
s_{\alpha_2}c_{\beta-\alpha_1}
\left[
M_{H_1}^2
-s_{\alpha_3}^2M_{H_2}^2
-c_{\alpha_3}^2M_{H_3}^2
\right]
+s_{\alpha_3}c_{\alpha_3}s_{\beta-\alpha_1}
\left[
M_{H_2}^2-M_{H_3}^2
\right]
\Bigg\}.
\eeq
Since $\operatorname{Im}\lambda_5=0$ implies
$\operatorname{Im}(m_{12}^2)=0$ through
\autoref{eq-mincond3}, all potentially complex parameters
of the scalar potential become real. As we show below, all
CP-conserving limits satisfy $\operatorname{Im}\lambda_5=0$.

To discuss the SM-like Higgs state, it is particularly useful to
introduce the Higgs basis $\{\mathcal{H}_1,\mathcal{H}_2\}$, in which
the entire electroweak VEV resides in a single doublet.
The transformation from
$\{\Phi_1,\Phi_2\}$ is~\cite{Lavoura:1994fv,Botella:1994cs,Davidson:2005cw,Haber:2010bw,Ginzburg:2002wt}
\beq
\label{eq-H-Phi-basis}
\left(
\begin{array}{c}
\mathcal{H}_1\\
\mathcal{H}_2
\end{array}
\right)
=
\left(
\begin{array}{cc}
c_\beta & s_\beta\\
-s_\beta & c_\beta
\end{array}
\right)
\left(
\begin{array}{c}
\Phi_1\\
\Phi_2
\end{array}
\right),
\eeq
with the decomposition
\beq
\label{eq-H12}
\mathcal{H}_1
=
\left(
\begin{array}{c}
G^+\\
\dfrac{1}{\sqrt{2}}\left(v+H^0+iG^0\right)
\end{array}
\right),
\qquad
\mathcal{H}_2
=
\left(
\begin{array}{c}
H^+\\
\dfrac{1}{\sqrt{2}}\left(R_2+iI_2\right)
\end{array}
\right).
\eeq
Here, $G^\pm$ and $G^0$ are the Goldstone bosons and $H^\pm$ is the
physical charged Higgs boson. 
Only $\mathcal{H}_1$ acquires a
VEV, so $H^0$ lies along the electroweak vacuum direction and carries
the SM tree-level couplings to gauge bosons and fermions. It is not,
in general, a mass eigenstate.

The neutral mass eigenstates are related to the Higgs-basis fields
through the orthogonal matrix $\mathbf{T}$~\cite{Branco:2011iw},
\beq
\label{eq-T-def}
\left(
\begin{array}{c}
H_1\\
H_2\\
H_3
\end{array}
\right)
\equiv
\mathbf{T}^T
\left(
\begin{array}{c}
H^0\\
R_2\\
I_2
\end{array}
\right),
\eeq
so that $T_{ai}$ gives the component of the Higgs-basis field $a$ in
the mass eigenstate $H_i$. 
Combining
\autoref{eq-H-Phi-basis} with \autoref{eq-matrix-R} gives
\beq
\label{eq-fullT}
{\setlength{\arraycolsep}{10pt}
\mathbf{T}
=
\begin{pmatrix}
c_{\beta-\alpha_1}c_{\alpha_2}
&
-c_{\beta-\alpha_1}s_{\alpha_2}s_{\alpha_3}
+s_{\beta-\alpha_1}c_{\alpha_3}
&
-c_{\beta-\alpha_1}s_{\alpha_2}c_{\alpha_3}
-s_{\beta-\alpha_1}s_{\alpha_3}
\\
-s_{\beta-\alpha_1}c_{\alpha_2}
&
c_{\beta-\alpha_1}c_{\alpha_3}
+s_{\beta-\alpha_1}s_{\alpha_2}s_{\alpha_3}
&
-c_{\beta-\alpha_1}s_{\alpha_3}
+s_{\beta-\alpha_1}s_{\alpha_2}c_{\alpha_3}
\\
s_{\alpha_2}
&
c_{\alpha_2}s_{\alpha_3}
&
c_{\alpha_2}c_{\alpha_3}
\end{pmatrix}}.
\eeq

We now identify the CP-conserving limits. In the parametrization of
$\mathbf{R}$ in \autoref{eq-R}, $\alpha_1$ rotates the two CP-even
weak-basis fields, whereas $\alpha_2$ and $\alpha_3$ govern their
mixing with the CP-odd direction $I_2$. The mixing angles themselves,
however, are not basis-independent measures of CP violation:
both vanishing and nonvanishing values can correspond to
CP-conserving configurations. For a nondegenerate neutral-Higgs
spectrum, CP conservation requires one mass eigenstate to be
purely CP odd. There are three possible configurations.

First, $H_1$ becomes purely CP odd for
$\alpha_2=\pm\pi/2$, with $\alpha_3$ arbitrary:
\beq
\label{eq-T-H1-CPodd}
\left.
\mathbf{T}^T
\right|_{H_1:\,\mathrm{CP\text{-}odd}}
=
\begin{pmatrix}
0 & 0 & \pm1\\
-s_{\alpha_1\pm\alpha_3-\beta}
&
c_{\alpha_1\pm\alpha_3-\beta}
&
0\\
\mp c_{\alpha_1\pm\alpha_3-\beta}
&
\mp s_{\alpha_1\pm\alpha_3-\beta}
&
0
\end{pmatrix}.
\eeq
Second, $H_2$ becomes purely CP odd for
$\alpha_2=0$ and $\alpha_3=\pm\pi/2$:
\beq
\label{eq-T-H2-CPodd}
\left.
\mathbf{T}^T
\right|_{H_2:\,\mathrm{CP\text{-}odd}}
=
\begin{pmatrix}
c_{\beta-\alpha_1}
&
-s_{\beta-\alpha_1}
&
0\\
0 & 0 & \pm1\\
\mp s_{\beta-\alpha_1}
&
\mp c_{\beta-\alpha_1}
&
0
\end{pmatrix}.
\eeq
Finally, $H_3$ becomes purely CP odd for
$\alpha_2=\alpha_3=0$:
\beq
\label{eq-T-H3-CPodd}
\left.
\mathbf{T}^T
\right|_{H_3:\,\mathrm{CP\text{-}odd}}
=
\begin{pmatrix}
c_{\beta-\alpha_1}
&
-s_{\beta-\alpha_1}
&
0\\
s_{\beta-\alpha_1}
&
c_{\beta-\alpha_1}
&
0\\
0 & 0 & 1
\end{pmatrix}.
\eeq
As expected, $\operatorname{Im}\lambda_5$ in
\autoref{eq-Imlm5} vanishes in all three limits: the overall factor
$c_{\alpha_2}$ vanishes in \autoref{eq-T-H1-CPodd};
$s_{\alpha_2}=c_{\alpha_3}=0$ removes both terms in
\autoref{eq-T-H2-CPodd}; and
$s_{\alpha_2}=s_{\alpha_3}=0$ does the same in
\autoref{eq-T-H3-CPodd}.

In this work, we study the Type-I C2HDM in the inverted scenario,
where the observed 125~GeV Higgs boson is identified with one of the
two heavier neutral states. We distinguish two cases:
\beq
\label{eq-IS-def}
\text{Inverted scenario:}\qquad
\begin{cases}
\text{Case~1:}~~&H_2=h_{125},\\
\text{Case~2:}~~&H_3=h_{125}.
\end{cases}
\eeq
In both cases, the neutral BSM Higgs sector contains two states,
which we label according to their masses as
\beq
H_{\rm light}\equiv H_1,
\qquad
H_{\rm heavy}\equiv
\begin{cases}
H_3, & \text{for Case~1},\\
H_2, & \text{for Case~2}.
\end{cases}
\eeq
This assignment determines which CP-conserving limits are available
in each case. In the CP-conserving limit, $h_{125}$ is CP even, so
the purely CP-odd state must belong to the BSM sector.
Accordingly, \autoref{eq-T-H1-CPodd} applies to both cases,
\autoref{eq-T-H3-CPodd} only to Case~1, and
\autoref{eq-T-H2-CPodd} only to Case~2.

\subsection{Higgs couplings and the alignment limit}
\label{subsec:couplings}

Having established the neutral-Higgs mixing matrices $\mathbf{R}$ and
$\mathbf{T}$, we now turn to the couplings of the neutral Higgs bosons
to gauge bosons and fermions, as well as the conditions for exact
Higgs alignment. The $H_iV_\mu V_\nu$ vertex
($V=W^\pm,Z$) is parametrized as
\begin{equation}
\label{eq-cHiVV-def}
i\,c(H_iVV)\,g_{\mu\nu}\,g_Vm_V,
\end{equation}
where $g_W=g$ and $g_Z=g/\cw$, with $\cw=\cos\theta_W$.
The gauge coupling modifiers are given by the first row of
$\mathbf{T}$,
\begin{equation}
\label{eq-ci-T}
c(H_iVV)=T_{1i},
\qquad
\sum_{i=1}^3 c^2(H_iVV)=1,
\end{equation}
where the sum rule follows from the orthogonality of $\mathbf{T}$.
A complete set of C2HDM couplings is given in Appendix~A of
Ref.~\cite{Fontes:2017zfn}.

The Yukawa interactions of a fermion $\psi_f$ with mass $m_f$ are
written as
\begin{equation}
\label{eq-Yukawa-Lg}
{\cal L}_Y
=
-\sum_{i=1}^3\sum_f
\frac{m_f}{v}\,
\bar{f}
\left[
c^e(H_iff)
+i\,c^o(H_iff)\gamma_5
\right]
f H_i,
\end{equation}
where $c^e(H_iff)$ and $c^o(H_iff)$ denote the CP-even and
CP-odd Yukawa coupling modifiers, respectively. In Type-I, the CP-even modifiers are flavor universal, while the
CP-odd modifiers have equal magnitudes, with opposite signs between
up- and down-type fermions:
\beq
\label{eq-cf-typeI}
\begin{split}
c^e(H_itt)
&=
c^e(H_ibb)
=
c^e(H_i\tau\tau)
=
\frac{R_{i2}}{s_\beta},
\\
c^o(H_itt)
&=
-c^o(H_ibb)
=
-c^o(H_i\tau\tau)
=
-\frac{R_{i3}}{\tb}.
\end{split}
\eeq

For the phenomenological discussion that follows, it is convenient to
recast the top and tau Yukawa interactions in terms of an overall
strength $\kappa_f^{H_i}$ and a CP-mixing angle $\alpha_f^{H_i}$:
\beq
\label{eq-kappa-alpha}
{\cal L}_Y
=
-\sum_{i=1}^3\sum_{f=t,\tau}
\frac{m_f}{v}\,
\kappa_f^{H_i}\,
\bar f
\left[
\cos\alpha_f^{H_i}
+i\gamma_5\sin\alpha_f^{H_i}
\right]
fH_i,
\eeq
where
\beq
\kappa_f^{H_i}
=
\sqrt{
\left[c^e(H_iff)\right]^2
+
\left[c^o(H_iff)\right]^2
},
\qquad
\tan\alpha_f^{H_i}
=
\frac{c^o(H_iff)}{c^e(H_iff)}.
\eeq
Thus,
$\kappa_f^{H_i}$ measures the overall Yukawa coupling strength
relative to the SM value, while $\alpha_f^{H_i}$ determines its CP
composition. In Type-I,
\autoref{eq-cf-typeI} gives
$\tan\alpha_t^{H_i}=-\tan\alpha_\tau^{H_i}$, and hence
$\alpha_t^{H_i}=-\alpha_\tau^{H_i}$ for a common choice of angular
branch. The two quantities, $\kappa_f^{H_i}$  and  $\alpha_f^{H_i}$, should be considered together: a large
CP-mixing angle alone does not imply an observable CP-violating
signal. The value $|\alpha_\tau^{H_i}|=\pi/4$, for instance,
corresponds to 
maximal CP mixing in the Yukawa sector, but a strongly suppressed
$\kappa_\tau^{H_i}$ would make such a configuration difficult to
probe experimentally.

We now turn to the exact Higgs alignment limit, in which $h_{125}$
coincides with the Higgs-basis field $H^0$ and its gauge and Yukawa
couplings recover their SM values,
\beq
c(h_{125}VV)=1,
\qquad
c^e(h_{125}u \bar{u})=1,
\qquad
c^o(h_{125}u \bar{u})=0.
\eeq
Since $c(H_iVV)=T_{1i}$, exact alignment corresponds to $T_{1i}=1$,
choosing the sign of the gauge coupling of $h_{125}$ such that
$c(h_{125}VV)>0$.

For Case~1 ($H_2=h_{125}$), exact alignment requires $T_{12}=1$, which
within our angular convention is realized by
\beq
\label{eq-Halign-conditions-case1}
\begin{aligned}
\text{Case~1:}\quad
&\left\{
\alpha_3=0,\ 
\beta-\alpha_1=\tfrac{\pi}{2}
\right\}
\\
&\quad\text{or}\quad
\left\{
\alpha_2=\tfrac{\pi}{2},\
\beta-\alpha_1-\alpha_3=\tfrac{\pi}{2}
\right\}
\\
&\quad\text{or}\quad
\left\{
\alpha_2=-\tfrac{\pi}{2},\
\beta-\alpha_1+\alpha_3=\tfrac{\pi}{2}
\right\}.
\end{aligned}
\eeq
For Case~2 ($H_3=h_{125}$), exact alignment requires $T_{13}=1$, realized by
\beq
\label{eq-Halign-conditions-case2}
\begin{aligned}
\text{Case~2:}\quad
&\left\{
\alpha_3=\pm\tfrac{\pi}{2},\
\beta-\alpha_1=\mp\tfrac{\pi}{2}
\right\}
\\
&\quad\text{or}\quad
\left\{
\alpha_2=\tfrac{\pi}{2},\
\beta-\alpha_1-\alpha_3=\pi
\right\}
\\
&\quad\text{or}\quad
\left\{
\alpha_2=-\tfrac{\pi}{2},\
\beta-\alpha_1+\alpha_3=0
\right\}.
\end{aligned}
\eeq
Every branch yields $h_{125}=H^0$ and
$\operatorname{Im}\lambda_5=0$, as follows directly from
\autoref{eq-Imlm5}. Combined with \autoref{eq-mincond3}, this means
that exact Higgs alignment implies
CP conservation in the  C2HDM with softly broken $Z_2$ symmetry.

The last two branches in each case arise from the non-uniqueness
of the angular parametrization in \autoref{eq-R} at
$\alpha_2=\pm\pi/2$. At these values, $\mathbf{R}$ depends on
$\alpha_1$ and $\alpha_3$ only through the combinations
$\alpha_1+\alpha_3$ for $\alpha_2=\pi/2$ and
$\alpha_1-\alpha_3$ for $\alpha_2=-\pi/2$.
Consequently, different pairs of $(\alpha_1,\alpha_3)$ can
represent exactly the same mixing matrix. The continuous lines
in the last two alignment branches therefore do not correspond
to distinct physical configurations.\footnote{The alignment
condition presented in Ref.~\cite{Abouabid:2021yvw} corresponds to a
particular point along this continuous line of equivalent
parametrizations.}

To quantify departures from exact alignment, we introduce
\beq
\label{eq-delta-align}
\delta_{H\text{-align}}
=
\begin{cases}
\sqrt{1-c^2(H_2VV)} & \text{for Case~1};\\[2pt]
\sqrt{1-c^2(H_3VV)} & \text{for Case~2},
\end{cases}
\eeq
so that $0\leq\delta_{H\text{-align}}\leq1$, with
$\delta_{H\text{-align}}=0$ at exact alignment. Using the sum rule in
\autoref{eq-ci-T}, the same quantity can be written as
\beq
\label{eq-delta-align-BSM}
\delta_{H\text{-align}}
=
\sqrt{
c^2(H_{\rm light}VV)
+
c^2(H_{\rm heavy}VV)
},
\eeq
so that $\delta_{H\text{-align}}$ measures the total gauge coupling
strength carried by the two neutral BSM Higgs states.

\subsection{Measures of CP violation}
\label{subsec:CPV-measures}

Several complementary measures of CP violation in the scalar sector
have been proposed in the literature~\cite{Mendez:1991gp,Branco:1999fs,Khater:2003ym,Fontes:2015xva}.
In this work, we employ three classes: the normalized global measure
$\xiv$ for the gauge sector; the dimensionless basis invariants
$\operatorname{Im}J_1$, $\operatorname{Im}J_2$, and
$\operatorname{Im}J_{30}$; and, for the Yukawa sector, the CP-mixing
angles $\alpha_f^{H_i}$ of \autoref{eq-kappa-alpha}. We do not use
the global Yukawa-sector measure of Ref.~\cite{Khater:2003ym}, which
in Type-I reads
$\zeta_f
=
2\sum_{i=1}^3
\left(R_{i2}R_{i3}\right)^2$,
since it characterizes the Yukawa sector as a whole rather than any
single experimentally accessible coupling.

The gauge-sector measure $\xiv$ is defined as~\cite{Mendez:1991gp,Fontes:2017zfn}
\begin{equation}
\label{eq-xiv}
\xiv
=
27\left[
c(H_1VV)c(H_2VV)c(H_3VV)
\right]^2
=
27\prod_{i=1}^3 T_{1i}^2,
\end{equation}
and satisfies $0\leq\xiv\leq1$, with the normalization fixed by the
sum rule of \autoref{eq-ci-T}. A nonzero value requires all three
neutral states to couple to gauge bosons, which is possible only
if CP is violated. Thus, a nonzero $\xiv$ signals CP violation in
the gauge couplings.

A complementary characterization of CP violation is provided by
three dimensionless quantities,
$\operatorname{Im}J_1$, $\operatorname{Im}J_2$, and
$\operatorname{Im}J_{30}$, which are invariant under changes of
basis in the scalar-doublet space.
The conditions for CP violation in
the 2HDM were originally formulated in terms of the basis invariants
$\operatorname{Im}J_1$, $\operatorname{Im}J_2$, and
$\operatorname{Im}J_3$ in Refs.~\cite{Lavoura:1994fv,Gunion:2005ja}.
Following Ref.~\cite{Grzadkowski:2014ada}, we use
$\operatorname{Im}J_{30}$ in place of $\operatorname{Im}J_3$,
since the latter contains terms proportional to
$\operatorname{Im}J_1$ and $\operatorname{Im}J_2$ alongside an
independent contribution, whereas $\operatorname{Im}J_{30}$ isolates
that independent contribution in a compact ``atomic'' form more
directly connected to physical amplitudes. CP is conserved if and
only if
\beq
\operatorname{Im}J_1
=
\operatorname{Im}J_2
=
\operatorname{Im}J_{30}
=
0.
\eeq

The three invariants can be expressed in terms of physical masses
and couplings as~\cite{Grzadkowski:2014ada}
\beq
\label{eq-ImJ1}
\operatorname{Im}J_1
=
\frac{1}{v^5}
\left|
\begin{matrix}
q_1 & q_2 & q_3 \\
e_1 & e_2 & e_3 \\
e_1M_{H_1}^2 & e_2M_{H_2}^2 & e_3M_{H_3}^2
\end{matrix}
\right|,
\eeq
\beq
\label{eq-ImJ2}
\operatorname{Im}J_2
=
\frac{2}{v^9}
\left|
\begin{matrix}
e_1 & e_2 & e_3 \\
e_1M_{H_1}^2 & e_2M_{H_2}^2 & e_3M_{H_3}^2 \\
e_1M_{H_1}^4 & e_2M_{H_2}^4 & e_3M_{H_3}^4
\end{matrix}
\right|,
\eeq
\beq
\label{eq-ImJ30}
\operatorname{Im}J_{30}
=
\frac{1}{v^5}
\left|
\begin{matrix}
e_1 & e_2 & e_3 \\
q_1 & q_2 & q_3 \\
q_1M_{H_1}^2 & q_2M_{H_2}^2 & q_3M_{H_3}^2
\end{matrix}
\right|,
\eeq
where
\beq
e_i
\equiv
v\,c(H_iVV)
=
vT_{1i},
\qquad
\sum_{i=1}^3 e_i^2=v^2,
\eeq
and $q_i$ is the trilinear $H_iH^+H^-$ coupling, defined through
the scalar potential by $V_\Phi\supset q_iH_iH^+H^-$~\cite{Grzadkowski:2014ada}.
For the softly broken $Z_2$ C2HDM considered here,
\beq
\label{eq-ei-qi}
\begin{split}
q_i
&=
\frac{2e_i}{v^2}M_{H^\pm}^2
-\frac{R_{i2}v_1+R_{i1}v_2}{v_1v_2}\,\overline{M}^2
+\frac{g_i}{v^2v_1v_2}M_{H_i}^2
+\frac{R_{i3}v^3}{2v_1v_2}\,
\operatorname{Im}\lambda_5,
\\
g_i
&=
v_1^3R_{i2}+v_2^3R_{i1},
\end{split}
\eeq
with
$\overline{M}^2\equiv\operatorname{Re}(m_{12}^2)/(s_\beta c_\beta)$.

These invariants have several useful features. First, they are
basis independent by construction, and the expressions above involve
only physical masses and bosonic couplings. Second, because they
involve only the bosonic sector, they are independent of the
Yukawa type. Third, they are related to characteristic amplitudes
involving neutral and charged Higgs bosons~\cite{Grzadkowski:2014ada}.
In particular, $\operatorname{Im}J_1$ is probed through
$Z^*\to H_i^*H_j^*\to(V_1V_2)(H^+H^-)$, where
$V_1V_2=ZZ$ or $W^+W^-$. When the $V_1V_2$ and $H^+H^-$
systems have equal invariant masses, the amplitude becomes
proportional to $\operatorname{Im}J_1$.
The invariant $\operatorname{Im}J_2$ enters
$Z^*\to H_i^*H_j^*\to(V_1V_2)(V_3V_4)$, with
$V_1V_2,V_3V_4=ZZ$ or $W^+W^-$, as well as the loop-induced
$ZZZ$ vertex. After summing over the intermediate neutral Higgs
states, the corresponding amplitudes are directly proportional to
$\operatorname{Im}J_2$. Finally,
$\operatorname{Im}J_{30}$ is probed through
$Z^*\to H_i^*H_j^*\to(H^+H^-)(H^+H^-)$ and the
loop-induced $ZH^+H^-$ vertex. A common ingredient in all these
processes is the $ZH_iH_j$ coupling, which is proportional to
$\epsilon_{ijk}e_k$ and hence antisymmetric under
$i\leftrightarrow j$.

Among the three invariants, $\operatorname{Im}J_2$ is directly
related to the gauge-sector measure $\xiv$. Using $e_i=vT_{1i}$,
the determinant in \autoref{eq-ImJ2} factorizes into a Vandermonde
product in the squared masses, giving
\beq
\label{eq-ImJ2-xiV}
\left|\operatorname{Im}J_2\right|
=
\frac{2}{\sqrt{27}}\sqrt{\xiv}\,
\frac{
\left|
(M_{H_1}^2-M_{H_2}^2)
(M_{H_1}^2-M_{H_3}^2)
(M_{H_2}^2-M_{H_3}^2)
\right|
}{v^6}.
\eeq
Thus $\operatorname{Im}J_2$ supplements the gauge sector CP violation
information contained in $\xiv$ with the neutral-Higgs mass
splittings. Consequently, $\operatorname{Im}J_2$ is suppressed
when any two neutral Higgs bosons are nearly degenerate, even
when $\xiv$ remains sizable.

\section{Comprehensive Scan}
\label{sec:scan}

In this section we describe our scanning methodology, including the choice
of input parameters and the theoretical and experimental constraints
imposed, with particular emphasis on the electron electric dipole moment
(eEDM). We employ the \code{HiggsTools} branch of the public code
\code{ScannerS~v2.0.2}~\cite{Coimbra:2013qq,Muhlleitner:2020wwk}, which
implements the C2HDM, to explore the parameter space and to impose the
relevant theoretical and experimental constraints.

At tree level, the scalar sector can be parametrized by the nine quantities
\beq
\left\{
m_1,\,
m_2,\,
M_{H^\pm},\,
\alpha_1,\,
\alpha_2,\,
\alpha_3,\,
\tb,\,
\operatorname{Re}(m_{12}^2),\,
v
\right\},
\eeq
where $m_1$ and $m_2$ are the masses of two neutral scalars, while the
mass $m_3$ of the remaining neutral scalar is a derived
quantity~\cite{Fontes:2017zfn}. A direct random scan over this
parametrization is inefficient at locating parameter points compatible
with the precision measurements of the 125~GeV Higgs boson. To improve
the sampling efficiency, \code{ScannerS} provides an alternative input
parametrization based on the physical properties of one neutral Higgs
boson $H_a$, which we identify with the observed 125~GeV
state~\cite{Muhlleitner:2020wwk}:
\begin{equation}
\label{eq-param-C2HDM-ScannerS}
\left\{
m_{H_a},~
m_{H_b},~
\mch,~
\tb,~
\operatorname{Re}(m_{12}^2),~
c^2(H_aVV),~
|c(H_at\bar{t})|^2,~
\operatorname{sign}(R_{a3}),~
R_{b3}
\right\}.
\end{equation}
Here, $m_{H_a}=125~\text{GeV}$, $c(H_aVV)$ is the $H_aVV$ coupling
normalized to its SM value as defined in \autoref{eq-cHiVV-def}, and
$
|c(H_at\bar{t})|^2
=
\left[c^e(H_at\bar{t})\right]^2
+
\left[c^o(H_at\bar{t})\right]^2
$
parametrizes the overall strength of the top Yukawa coupling, including
both its CP-even and CP-odd components. The mass of the remaining
neutral Higgs boson $H_c$ is then determined by~\cite{Fontes:2017zfn}
\begin{equation}
\label{eq-mHc}
m_{H_c}^2
=
\frac{
m_{H_a}^2R_{a3}(R_{a2}\tb-R_{a1})
+
m_{H_b}^2R_{b3}(R_{b2}\tb-R_{b1})
}{
R_{c3}(R_{c1}-R_{c2}\tb)
}.
\end{equation}
A negative value of $m_{H_c}^2$ renders a parameter point unphysical;
such points are rejected internally by \code{ScannerS} and never appear
in the output.

The input parameters are randomly sampled over the ranges
\begin{equation}
\label{eq:scan_ranges}
\begin{alignedat}{3}
m_{H_b} &\in [15,124]\,\text{GeV}, &\qquad
\mch &\in [90,700]\,\text{GeV}, &\qquad
\tb &\in [0.5,50],\\
\operatorname{Re}(m_{12}^2)
&\in [0,10^5]\,\text{GeV}^2, &\qquad
\operatorname{sign}(R_{a3}) &\in \{\pm1\}, &\qquad
R_{b3} &\in [-1,1],\\
c^2(H_aVV) &\in [0.81,1.0], &\qquad
|c(H_at\bar{t})|^2 &\in [0.49,1.188].
\end{alignedat}
\end{equation}
The ranges of $c^2(H_aVV)$ and $|c(H_at\bar{t})|^2$ are chosen to
cover the parameter region consistent with recent Higgs precision
measurements~\cite{CMS:2026zxu}.

Depending on the input parameters, $H_c$ can be the lightest,
intermediate, or heaviest neutral Higgs boson. We therefore reorder
$\{H_a,H_b,H_c\}$ according to their masses and identify the resulting
mass eigenstates as $\{H_1,H_2,H_3\}$, with
$M_{H_1}<M_{H_2}<M_{H_3}$. The mixing angles $\alpha_{1,2,3}$ in
\autoref{eq-R} are defined with respect to this mass-ordered basis.
Since $m_{H_b}<m_{H_a}=125~\text{GeV}$ throughout the scan, the
observed Higgs boson can only be identified with $H_2$ or $H_3$.
We accordingly classify the parameter points into Case~1, with
$H_2=h_{125}$, and Case~2, with $H_3=h_{125}$, as defined in
\autoref{eq-IS-def}.

Each generated parameter point is subjected to the following constraints.
\begin{enumerate}[label=(\roman*),leftmargin=*,itemsep=2pt]
\item \textit{Theoretical requirements.}
We require the scalar potential to be bounded from
below~\cite{Ivanov:2006yq} and impose perturbative unitarity by requiring
the absolute values of the eigenvalues of the tree-level $2\to2$
scalar-scattering matrices to remain below $8\pi$. In addition, we
require the electroweak vacuum to be the global minimum of the scalar
potential~\cite{Ivanov:2008cxa,Barroso:2012mj,Barroso:2013awa}.
\item \textit{Electroweak and flavor constraints.}
The parameter points are required to be consistent with electroweak
precision data at 95\% C.L., as described by the oblique parameters
$S$, $T$, and $U$~\cite{Peskin:1991sw}, using the global-fit values
reported by the Particle Data Group~\cite{ParticleDataGroup:2026mpi}.
Flavor constraints are imposed at the same confidence level, including
those from $B\to X_s\gamma$, neutral-meson mixing, and the rare decays
$B_{d,s}\to\mu^+\mu^-$, $B\to\tau\nu$, and
$B_s\to\phi\gamma$~\cite{Haller:2018nnx,Arbey:2017gmh,Sanyal:2019xcp,Misiak:2017bgg,Belle:2017hum,Belle:2014sac}.
\item \textit{Higgs collider data.}
We confront the model with Higgs collider data using the
\code{HiggsTools} framework (v1.1.3)~\cite{Bahl:2022igd}.
The compatibility of the observed 125~GeV state with the measured
LHC signal strengths is tested using \code{HiggsSignals}~\cite{Bechtle:2020uwn},
requiring
$
\Delta\chi^2
\equiv
\chi^2_{\rm C2HDM}-\chi^2_{\rm SM}
$
to lie within the adopted $2\sigma$ confidence region around the
SM best fit.

To avoid contamination of the high-resolution $\gamma\gamma$ and
$ZZ$ signals by an additional neutral scalar,\footnote{%
\code{HiggsSignals} assigns a mass resolution to each signal-strength
observable, and a neutral scalar contributes only if its mass lies
within the corresponding resolution window. For the high-resolution
channels, these windows are approximately
$[124.74,125.76]~\text{GeV}$ for $\gamma\gamma$ and
$[124.37,125.81]~\text{GeV}$ for $ZZ$~\cite{Bechtle:2020uwn}.}
we additionally require
\beq
|M_{H_c}-125~\text{GeV}|\geq1~\text{GeV},
\eeq
while $m_{H_b}\leq124~\text{GeV}$ holds by construction. Contributions
to lower-resolution channels are retained in the
\code{HiggsSignals} evaluation.
Direct searches for additional Higgs bosons are tested using
\code{HiggsBounds}~\cite{Bechtle:2020pkv}, which requires the predicted
signal rate of each BSM scalar to remain below the observed 95\% C.L.
upper limit in the most sensitive search channel at LEP, the Tevatron,
or the LHC.

\item \textit{Electron EDM.}
We impose the 90\% C.L. upper limit
\beq
|d_e|<4.1\times10^{-30}\,e\,\mathrm{cm}
\eeq
reported by the JILA collaboration~\cite{Roussy:2022cmp}.
We evaluate the eEDM using the implementation included in the
\code{HiggsTools} branch of \code{ScannerS}. It includes the
two-loop Barr--Zee contributions~\cite{Barr:1990vd,Abe:2013qla}
involving fermion, charged-Higgs, $W$-boson, and mixed
$H^\pm W^\mp$ loops, together with the neutral- and charged-current
kite diagrams~\cite{Altmannshofer:2020shb,Altmannshofer:2025nsl}.

In our previous analysis~\cite{Lee:2025nuj}, neither the kite
contributions nor the charm-quark Barr--Zee contribution was included.
Reference~\cite{Boto:2026gzj} subsequently showed that, in the Type-II
C2HDM, both contributions can have a non-negligible impact on the eEDM.
Moreover, including the kite diagrams is required for a complete
gauge-independent result. We therefore include both contributions
in the present analysis.

For the charm-quark Barr--Zee contribution, we use the corresponding
top-quark expressions with the replacement $m_t\to m_c$. This
substitution is sufficient because the top and charm quarks have
the same color representation, electric charge, and weak isospin,
and their reduced Yukawa couplings coincide in Type-I.

For the running fermion masses entering the eEDM calculation, we use
the SM running masses evaluated at the scale $Q=M_Z$
~\cite{Huang:2020hdv}:
\beq
m_t=168.26~\text{GeV},
\quad
m_b=2.839~\text{GeV},
\quad
m_\tau=1.728~\text{GeV},
\quad
m_c=0.620~\text{GeV}.
\eeq
The numerical impact of the kite diagrams and the charm-quark
contribution is examined in Sec.~\ref{sec:edm}.

\end{enumerate}

After imposing constraints (i)--(iii), we retain a total of
$5\times10^6$ parameter points. Imposing the eEDM bound in addition
leaves $313{,}514$ points in Case~1 and $353{,}859$ points in Case~2.
These constitute the viable samples used throughout the remainder
of our analysis.

As an additional check, we compare the CP-mixing angles of the
$h_{125}$ Yukawa couplings with the direct LHC constraints.
In the notation of \autoref{eq-kappa-alpha}, the Run-2 ATLAS
analysis excludes $|\alpha_t^{h_{125}}|>43^\circ$ at
95\% C.L.~\cite{ATLAS:2020ior}. For the tau Yukawa coupling,
ATLAS reports
$\alpha_\tau^{h_{125}}=9^\circ\pm34^\circ$ at 95\% C.L.~\cite{ATLAS:2022akr}, while CMS obtains
$\alpha_\tau^{h_{125}}=-1^\circ\pm19^\circ$ at 68\% C.L.~\cite{CMS:2021sdq}; both results are consistent with the
CP-even hypothesis.\footnote{The more recent CMS
measurement~\cite{CMS:2026hvv} gives
$\alpha_\tau^{h_{125}}=(36^{+33}_{-30})^\circ$ and is also
consistent with a CP-even coupling.}
As shown in Sec.~\ref{sec:yukawa}, the viable parameter points
satisfy $|\alpha_f^{h_{125}}|\lesssim8^\circ$ throughout.
Thus, the direct LHC constraints on the CP-mixing angles impose
no additional restrictions on our samples.

Finally, we determine the ultraviolet validity scale of each viable
parameter point. Even when the theoretical requirements of item~(i)
are satisfied at the electroweak scale, renormalization-group evolution
can cause perturbativity, unitarity, or vacuum stability to fail at
a higher scale~\cite{Machacek:1983tz,Machacek:1983fi,Machacek:1984zw,Haber:1993an,Luo:2002ti,Grimus:2004yh,Chakrabarty:2014aya,Das:2015mwa,Chakrabarty:2016smc,Kang:2022mdy}.
We define the cutoff scale $\Lambda_{\rm c}$ as the lowest scale at
which any of these conditions is violated:
\beq
\label{eq-cutoff}
\Lambda_{\rm c}
=
\min\left(
\Lambda_{\rm c}^{\rm pert},
\Lambda_{\rm c}^{\rm unit},
\Lambda_{\rm c}^{\rm stab}
\right).
\eeq
The perturbativity cutoff $\Lambda_{\rm c}^{\rm pert}$ is the scale
at which the condition $|\lambda_i|<4\pi$ $(i=1,\ldots,5)$ is first
violated~\cite{Biekotter:2022kgf}. The unitarity cutoff
$\Lambda_{\rm c}^{\rm unit}$ is the scale at which the absolute value
of any eigenvalue of the tree-level scalar--scalar scattering matrices
exceeds $8\pi$, while the vacuum-stability cutoff
$\Lambda_{\rm c}^{\rm stab}$ is the scale at which the scalar
potential ceases to be bounded from below.

For every parameter point satisfying constraints (i)--(iv), we evolve
the C2HDM couplings at two-loop order using the public code
\package{2HDME}~\cite{Oredsson:2018yho,Oredsson:2018vio}.
We match the C2HDM to the SM at the top-quark pole mass
$m_t^{\rm pole}=173.34~\text{GeV}$, adopt the boundary conditions
of Ref.~\cite{Oredsson:2018yho}, and determine $\Lambda_{\rm c}$
from \autoref{eq-cutoff}.

\section{Electron electric dipole moment}
\label{sec:edm}

In our scan, the eEDM provides the most restrictive single constraint
on the inverted C2HDM. Several individual two-loop contributions
can reach $\mathcal{O}(10^{-29})\,e\,\mathrm{cm}$, well above the
JILA bound. For some parameter points, however, cancellations among
these contributions are sufficiently strong to bring the total eEDM
below the experimental limit, allowing those points to remain viable.
This substantial suppression through cancellations is highly
nontrivial. We therefore first examine the structure of these
cancellations and then study the residual eEDM over the viable
parameter space and its implications for future experiments.

\subsection{Anatomy of the cancellation}
\label{subsec:edm-anatomy}

The phenomenologically relevant eEDM contributions arise at two
loops. For the discussion below, we organize them into five
components: the Barr--Zee contributions from a charged-Higgs loop
($d_e^{H^\pm}$) and a gauge-boson loop ($d_e^W$); the mixed
charged-current contribution mediated by $H^\pm W^\mp$
($d_e^{H^\pm W^\mp}$); the kite contribution
($d_e^{\rm kite}$); and the fermion-loop Barr--Zee contribution,
including the charm-quark term, which we denote by
$d_e^{f}$~\cite{Barr:1990vd,Abe:2013qla,Altmannshofer:2020shb}.
The individual contributions $d_e^W$, $d_e^{H^\pm W^\mp}$, and
$d_e^{\rm kite}$ are gauge dependent, whereas their sum is gauge
independent. \code{ScannerS} evaluates these contributions in the
background-field gauge with $\xi=1$.

\begin{figure}[t]
\centering
\includegraphics[width=\textwidth]{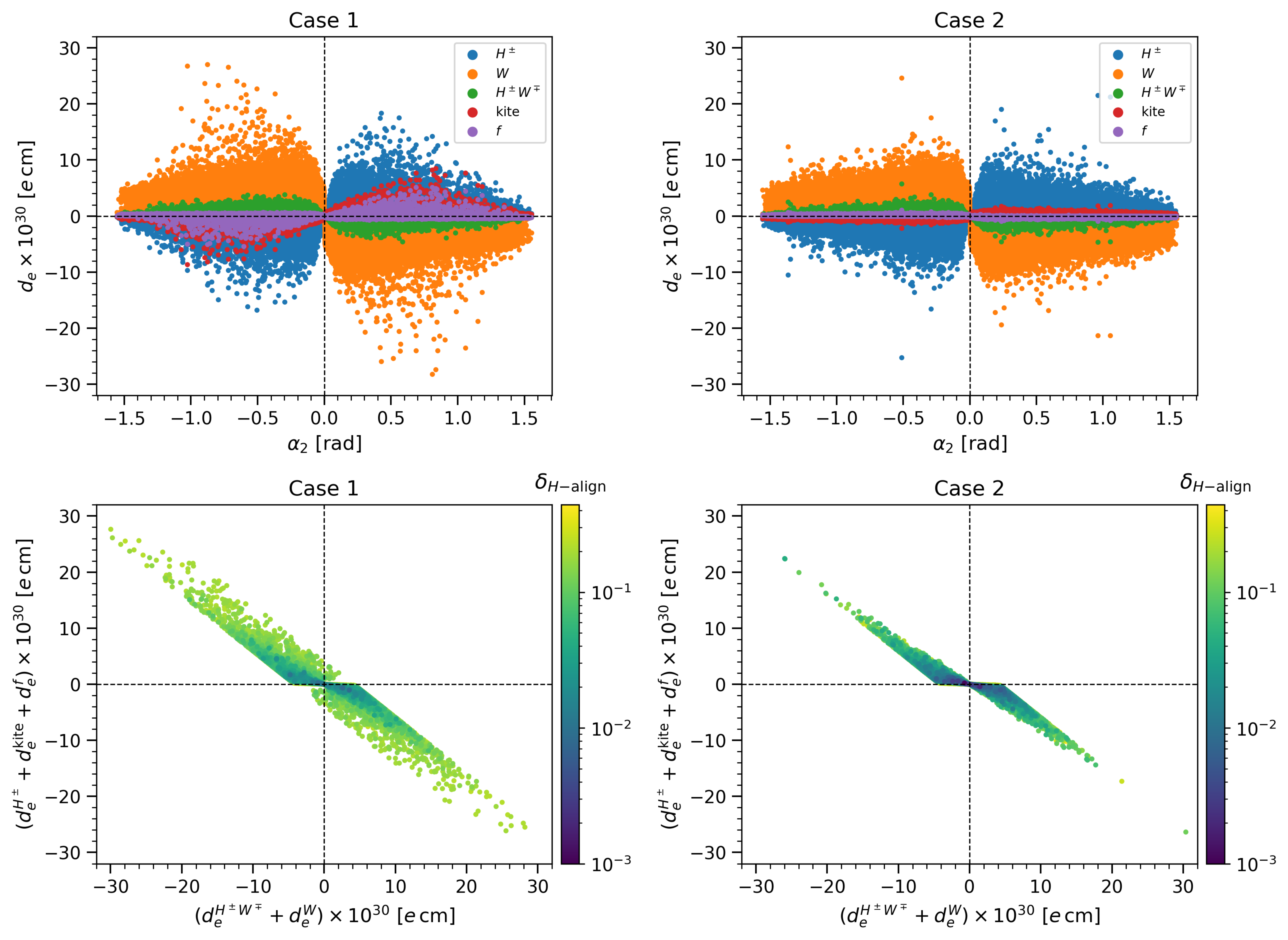}
\caption{\label{fig-de}%
Upper panels: individual eEDM contributions $d_e^{H^\pm}$, $d_e^W$,
$d_e^{H^\pm W^\mp}$, $d_e^{\rm kite}$, and $d_e^{f}$ as functions of
$\alpha_2$. Lower panels: correlation between
$d_e^{(1)}\equiv d_e^{H^\pm}+d_e^{\rm kite}+d_e^{f}$ and
$d_e^{(2)}\equiv d_e^W+d_e^{H^\pm W^\mp}$, with the parameter points
color-coded by the Higgs alignment measure
$\delta_{H\text{-align}}$ defined in \autoref{eq-delta-align}.
Points with smaller $\delta_{H\text{-align}}$ are plotted on top.
All points satisfy constraints (i)--(iv). The left (right) panels
correspond to Case~1 with $H_2=h_{125}$ (Case~2 with $H_3=h_{125}$).
The individual contributions are evaluated in the background-field
gauge with $\xi=1$; only their total sum is gauge independent.}
\end{figure}

The upper panels of \autoref{fig-de} display the individual eEDM
contributions as functions of $\alpha_2$. Two features stand out.
The first is their approximately antisymmetric distribution about
$\alpha_2=0$, which reflects the CP structure of the scalar sector.
Under the transformation
$(\alpha_2,\alpha_3)\to(-\alpha_2,-\alpha_3)$, the CP-violating
quantity $\operatorname{Im}\lambda_5$ in \autoref{eq-Imlm5}
changes sign, whereas the neutral-Higgs masses and the gauge-sector
CPV measure $\xiv$ remain unchanged.

This sign reversal is explicit, for example, in the neutral-Higgs
combination entering the $W$-loop contribution to $d_e$~\cite{Harnik:2012pb,Idegawa:2023bkh},
\begin{equation}
\label{eq-TTF}
\sum_{i=1}^{3} T_{1i}T_{3i}\,F_i
=
c_{\alpha_2}
\left\{
s_{\alpha_2}c_{\beta-\alpha_1}
\left[
F_1-s_{\alpha_3}^2F_2-c_{\alpha_3}^2F_3
\right]
+
s_{\alpha_3}c_{\alpha_3}s_{\beta-\alpha_1}
\left[
F_2-F_3
\right]
\right\},
\end{equation}
where $F_i\equiv F(M_{H_i})$ denotes the corresponding two-loop
function. Apart from the replacement
$F(M_{H_i}) \to M_{H_i}^2$, this expression has the same angular
dependence as $\operatorname{Im}\lambda_5$ and therefore changes
sign under $(\alpha_2,\alpha_3)\to(-\alpha_2,-\alpha_3)$.
Since our scan samples $\operatorname{sign}(R_{a3})=\pm1$
symmetrically, both CP-conjugate branches are populated, giving
rise to the approximately antisymmetric distributions observed
in the upper panels.

The second feature is the hierarchy and relative signs of the
individual contributions, which already reveal the cancellation
required to satisfy the eEDM bound. The two largest contributions
are $d_e^W$ and $d_e^{H^\pm}$, which generally enter with opposite
signs. Although smaller in magnitude than both $d_e^W$ and
$d_e^{H^\pm}$, the kite contribution remains sizable and typically
enters with the opposite sign to $d_e^W$, thereby reinforcing the
cancellation. Neglecting the kite diagrams would therefore
appreciably change the predicted eEDM.

The cancellation is displayed more directly in the lower panels of
\autoref{fig-de}. For diagnostic purposes in the fixed gauge, we
group the contributions into
$d_e^{(1)}=d_e^{H^\pm}+d_e^{\rm kite}+d_e^{f}$ and
$d_e^{(2)}=d_e^W+d_e^{H^\pm W^\mp}$.
The viable points lie in a narrow band close to
$d_e^{(1)}=-d_e^{(2)}$. Both grouped contributions can individually
reach several $10^{-29}\,e\,\mathrm{cm}$, yet their strong
cancellation keeps the total, gauge-independent eEDM below
the JILA bound.

The color coding reveals a clear correlation with Higgs alignment.
Throughout the viable parameter space,
\beq
\label{eq-dHalign-range}
\delta_{H\text{-align}}\lesssim4\times10^{-1}.
\eeq
Points closest to the alignment limit cluster near the origin of
the $d_e^{(1)}$--$d_e^{(2)}$ plane, where both contributions are
individually small. As $\delta_{H\text{-align}}$ increases, their
magnitudes grow and the viable points extend farther along the
anticorrelation band. Departure from alignment therefore controls
the typical size of the individual eEDM contributions, while
their mutual cancellation becomes increasingly important in
satisfying the JILA bound at larger misalignment.

\subsection{Lower envelope of $|d_e|$ and experimental prospects}
\label{subsec:edm-prospects}

Having established the cancellation mechanism, we now examine
the total eEDM over the full viable parameter space. Of particular
interest is its dependence on the degree of Higgs alignment.
If the two are correlated, improved eEDM sensitivity would translate
into a nontrivial constraint on the allowed misalignment, with
direct implications for Higgs precision measurements at future
colliders.

\begin{figure}[t]
\centering
\includegraphics[width=\textwidth]{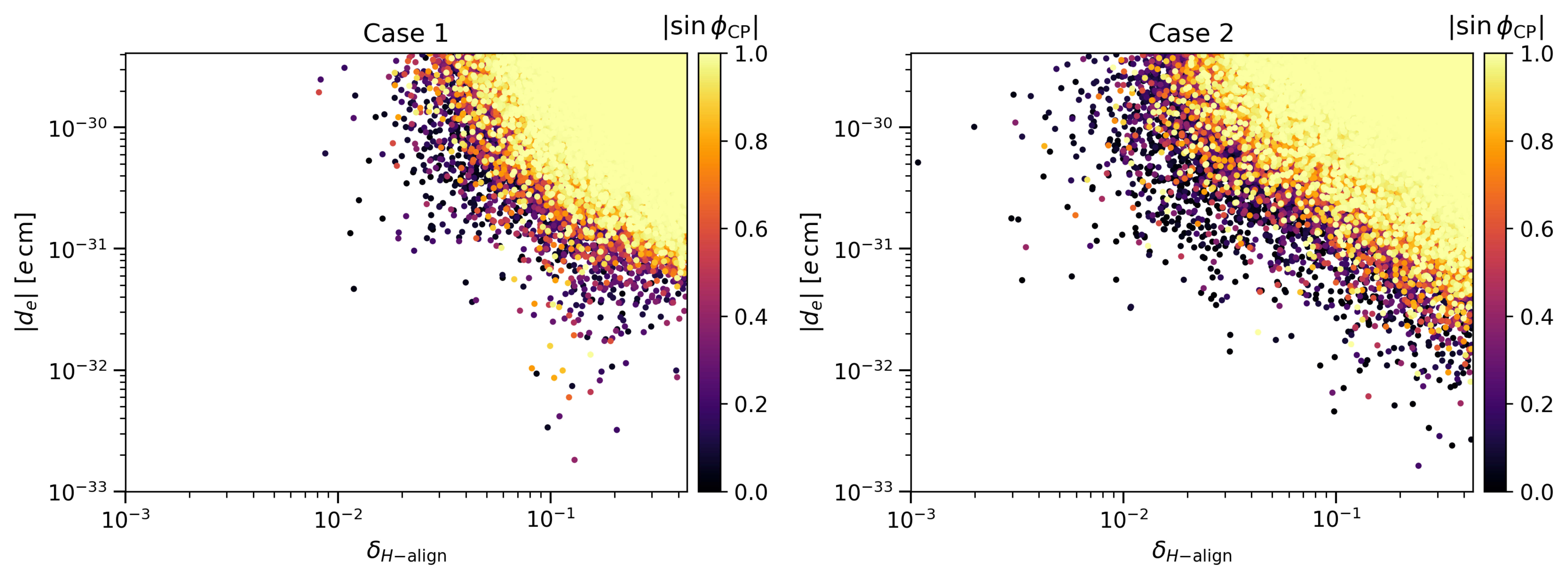}
\caption{\label{fig-de-dHalign-sinphiCP}%
Predicted $|d_e|$ as a function of the Higgs alignment measure
$\delta_{H\text{-align}}$, color-coded by $|\sin\phi_{\rm CP}|$,
with $\phi_{\rm CP}$ defined in \autoref{eq-phi-CP}, for the viable
parameter points. Points with larger $|\sin\phi_{\rm CP}|$ are
layered on top. The left (right) panel corresponds to Case~1
(Case~2).}
\end{figure}

\autoref{fig-de-dHalign-sinphiCP} shows $|d_e|$ as a function of
$\delta_{H\text{-align}}$ for all viable points. 
The left (right) panel corresponds to Case~1
(Case~2).
Since the JILA
bound is imposed in the scan, it sets the upper boundary of the
$|d_e|$ distribution, and viable points approach this bound
throughout the entire range of $\delta_{H\text{-align}}$.

More informative is the lower edge of the densely populated
distribution, which characterizes the smallest $|d_e|$ values
typically attained at a given $\delta_{H\text{-align}}$.
Around $\delta_{H\text{-align}}\sim5\times10^{-2}$, this edge
lies at approximately $\mathcal{O}(10^{-30})\,e\,\mathrm{cm}$
in both cases. As $\delta_{H\text{-align}}$ increases, it descends
steadily, reaching
$|d_e|\sim\mathcal{O}(10^{-32})\,e\,\mathrm{cm}$ at the largest
misalignment allowed by our scan,
$\delta_{H\text{-align}}\sim4\times10^{-1}$.
A few isolated points lie below this densely populated edge,
but they are too sparse to characterize the viable parameter
space.

This behavior should not be interpreted as a strict nonzero
lower bound on the eEDM. Exactly CP-conserving configurations
with $d_e=0$, as well as exact Higgs alignment, are theoretically
allowed. However, such configurations occupy measure-zero
subsets of the continuous parameter space and are therefore
not expected to be populated by a finite random scan.
The lower edge in \autoref{fig-de-dHalign-sinphiCP} should
accordingly be understood as an empirical feature of the
densely populated CP-violating region sampled in our analysis.

This trend is particularly interesting when compared with the
lower panels of \autoref{fig-de}, where the magnitudes of both
$d_e^{(1)}$ and $d_e^{(2)}$ grow with
$\delta_{H\text{-align}}$. The suppression of the total eEDM
at larger misalignment therefore does not arise from smaller
individual contributions, but from increasingly effective
cancellations between them.

An important consequence of this correlation is a complementarity
between future eEDM searches and Higgs precision measurements.
A stronger upper limit on $|d_e|$ preferentially removes points
close to alignment, while increasingly stringent Higgs alignment
constraints exclude the region in which $|d_e|$ can become
very small. Improvements in either observable therefore sharpen
the constraints imposed by the other in the inverted Type-I C2HDM.

The color coding by $|\sin\phi_{\rm CP}|$ provides an additional
view of this structure. Near-maximal CP phases, with
$|\sin\phi_{\rm CP}|\gtrsim0.9$, are abundant for
$\delta_{H\text{-align}}\gtrsim3\times10^{-2}$ and populate a
broad range of allowed eEDM values up to the JILA bound. The
points along the lower edge of the densely populated distribution,
by contrast, are predominantly associated with smaller
$|\sin\phi_{\rm CP}|$. Thus, the smallest eEDM values in the
populated parameter space are associated with appreciable
Higgs misalignment, effective cancellations among the individual
contributions, and a CP-violating phase away from its maximal
value.

\section{Parameter space with large CP violation}
\label{sec:largeCPV}

We now investigate the characteristics of the viable parameter space
supporting large CP violation in the gauge sector, quantified by the measure
$\xiv$ defined in \autoref{eq-xiv}.

\subsection{Origin of $\xiv\lesssim0.2$}
\label{subsec:xiV-ceiling}

Before presenting the scan results, it is useful to derive the upper
bound on $\xiv$ imposed by the Higgs alignment measure
$\delta_{H\text{-align}}$.
From \autoref{eq-delta-align} and \autoref{eq-delta-align-BSM}, we have
$c^2(h_{125}VV)=1-\delta_{H\text{-align}}^2$ and
$c^2(H_{\rm light}VV)+c^2(H_{\rm heavy}VV)=\delta_{H\text{-align}}^2$,
so that
$c^2(H_{\rm light}VV)\,c^2(H_{\rm heavy}VV)
\leq\delta_{H\text{-align}}^4/4$ and hence
\beq
\label{eq-xiV-factorized}
\xiv
\leq
\frac{27}{4}
\left(1-\delta_{H\text{-align}}^2\right)
\delta_{H\text{-align}}^4 .
\eeq
The bound is saturated when
\beq
\label{eq-max-xiv-condition}
c^2(H_{\rm light}VV)
=
c^2(H_{\rm heavy}VV)
=
\frac{\delta_{H\text{-align}}^2}{2},
\eeq
that is, when the two neutral BSM scalars have gauge couplings
of equal magnitude.
Three consequences follow.

First, large CP violation in the gauge sector requires a substantial
departure from Higgs alignment. Adopting $\xiv>0.1$ as our criterion
for large gauge-sector CP violation, \autoref{eq-xiV-factorized}
implies
\beq
\label{eq-xiV-implies-c2}
\xiv>0.1
\quad\Longrightarrow\quad
\delta_{H\text{-align}}>0.36,
\eeq
or equivalently $c^2(h_{125}VV)<0.87$. Improved measurements
constraining the $h_{125}VV$ coupling closer to its SM value
therefore translate directly into a stronger upper bound on $\xiv$,
independently of the remaining model parameters.

Second, the upper edge of the $\xiv$ distribution in our scan
is set by the range imposed on the $h_{125}VV$ coupling rather than
by an intrinsic limit of the C2HDM. Since the scan requirement
$c^2(h_{125}VV)\geq0.81$ in \autoref{eq:scan_ranges} implies
$\delta_{H\text{-align}}\leq0.436$, and the right-hand side of
\autoref{eq-xiV-factorized} increases with
$\delta_{H\text{-align}}$ over this range, we obtain
\beq
\label{eq-xiV-max}
\xiv\lesssim0.197.
\eeq
This explains the common numerical ceiling $\xiv\simeq0.2$
found in both cases.

Third, parameter points with $\xiv$ close to its upper bound
of $0.197$ must approach both the largest allowed misalignment
and the equal-magnitude condition for the gauge couplings
in \autoref{eq-max-xiv-condition}.
Quantitatively, these two conditions correspond to
\beq
\label{eq-max-xiv-numbers}
\xiv \simeq 0.197 \quad\Longrightarrow\quad
\left\{
\begin{array}{l}
\delta_{H\text{-align}}^{\rm max}\simeq0.436,
\\
 |c(H_{\rm light}VV)|
\simeq
|c(H_{\rm heavy}VV)|
\simeq
0.31,
\end{array}
\right.
\eeq
both of which are realized in the viable parameter space, as
shown in \autoref{fig-cHVV}.

\subsection{Neutral scalar masses}
\label{subsec:masses}

\begin{figure}[t]
\centering
\includegraphics[width=\textwidth]{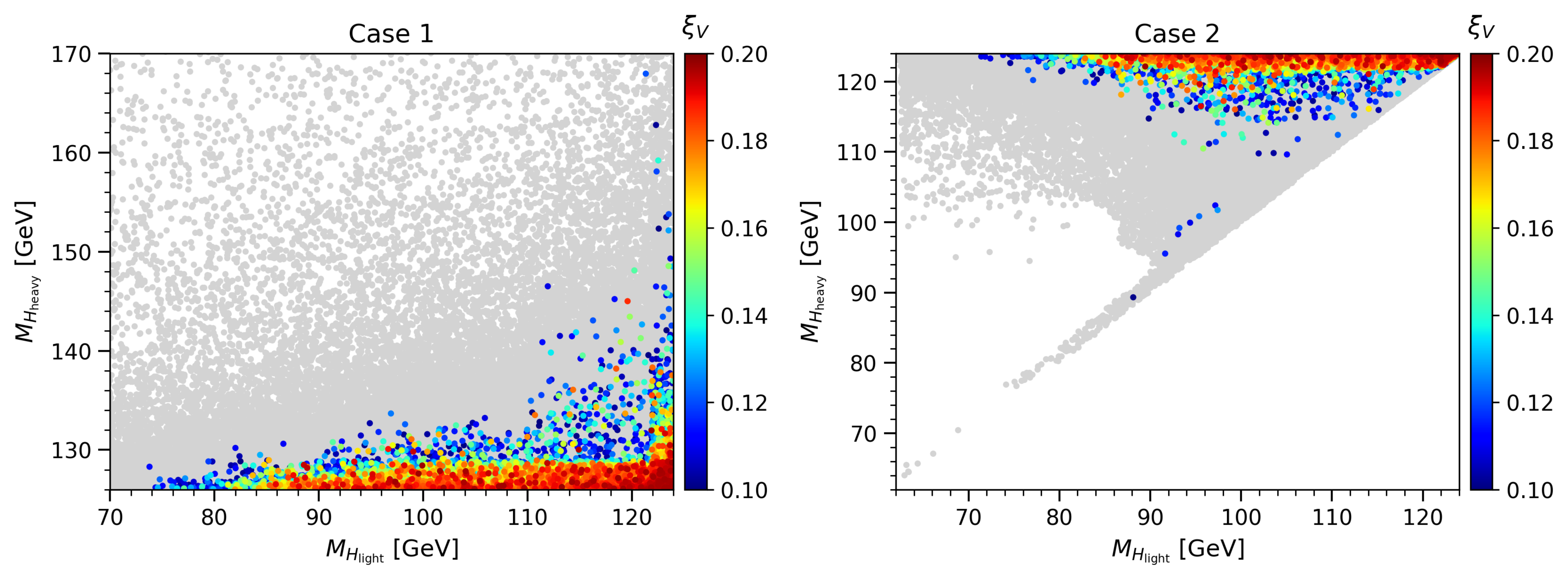}
\caption{\label{fig-masses}%
$M_{H_{\rm heavy}}$ versus $M_{H_{\rm light}}$.
Gray points satisfy all theoretical and experimental constraints,
including the JILA eEDM bound. Colored points additionally satisfy
$\xiv>0.1$, with the color denoting $\xiv$.
Points with larger $\xiv$ are plotted on top.
The left (right) panel corresponds to Case~1 (Case~2).
In the left panel, the vertical axis is truncated at
$170~\text{GeV}$, beyond which only a few isolated points remain.
}
\end{figure}

\autoref{fig-masses} shows the mass plane of the two neutral BSM
scalars. Throughout this section, gray points represent all viable
parameter points, while colored points additionally satisfy
$\xiv>0.1$, with the color indicating the value of $\xiv$.
In both cases, $\xiv$ approaches the upper bound of approximately
$0.2$ derived above, but the mass distributions associated with
large CP violation differ qualitatively between the two cases.

In Case~1, the viable gray points extend to
$M_{H_{\rm heavy}}\simeq220~\text{GeV}$, although the distribution
becomes increasingly sparse toward larger masses. For better
visibility of the densely populated region, we truncate the
vertical axis at $170~\text{GeV}$, beyond which only a few
isolated points remain.
Imposing $\xiv>0.1$ substantially compresses the spectrum:
the colored points are concentrated at
$M_{H_{\rm heavy}}\lesssim140~\text{GeV}$, with a sparse tail
extending to larger masses, primarily for
$M_{H_{\rm light}}\gtrsim120~\text{GeV}$.
Moreover, the upper edge of the $M_{H_{\rm heavy}}$ distribution
decreases as $\xiv$ increases, and the largest values of $\xiv$
occur when $M_{H_{\rm heavy}}$ approaches $125~\text{GeV}$ from
above. By comparison, $M_{H_{\rm light}}$ is much less restricted,
with the large-CPV points extending down to
$M_{H_{\rm light}}\simeq73~\text{GeV}$.

Case~2 exhibits a qualitatively different pattern. The viable
gray points occupy a broad region together with a narrow
near-degenerate strip,
$M_{H_{\rm light}}\simeq M_{H_{\rm heavy}}$, extending down to
masses around $63~\text{GeV}$. This strip almost entirely
disappears once $\xiv>0.1$ is required.
The large-CPV points are instead concentrated at
$M_{H_{\rm heavy}}\gtrsim110~\text{GeV}$, with only a few
isolated points below this range.
As $\xiv$ increases, $M_{H_{\rm heavy}}$ approaches
$125~\text{GeV}$ from below. The largest values of $\xiv$
therefore occur at small mass separations between
$H_{\rm heavy}$ and $h_{125}$. As in Case~1,
$M_{H_{\rm light}}$ remains comparatively weakly constrained.

Although the upper bound on $\xiv$ in \autoref{eq-xiV-factorized} contains no information
about the scalar masses, our scan reveals a common
phenomenological feature: large $\xiv$
restricts the masses of both neutral BSM scalars to the vicinity
of $h_{125}$. Requiring $\xiv>0.15$, for example, yields
\beq
\xiv>0.15\quad\Longrightarrow\quad
\left\{
\begin{array}{lll}
\text{Case~1:}
&
\Delta M_{H_{\rm light}}
\leq43.7~\text{GeV},
&
~~\Delta M_{H_{\rm heavy}}
\leq23.5~\text{GeV},
\\[5pt]
\text{Case~2:}
&
\Delta M_{H_{\rm light}}
\leq44.8~\text{GeV},
&
~~\Delta M_{H_{\rm heavy}}
\leq14.5~\text{GeV},
\end{array}
\right.
\eeq
where $\Delta M_{H_n}=|M_{H_n}-m_{h_{125}}|$ for the neutral BSM Higgs boson 
$H_n=H_{\rm light},H_{\rm heavy}$.
Increasingly large gauge-sector CP violation is thus accompanied
by an increasingly compressed neutral-Higgs spectrum around
$h_{125}$.

\subsection{$\tb$ and the charged Higgs mass}
\label{subsec:tb-mch}

\begin{figure}[t]
\centering
\includegraphics[width=\textwidth]{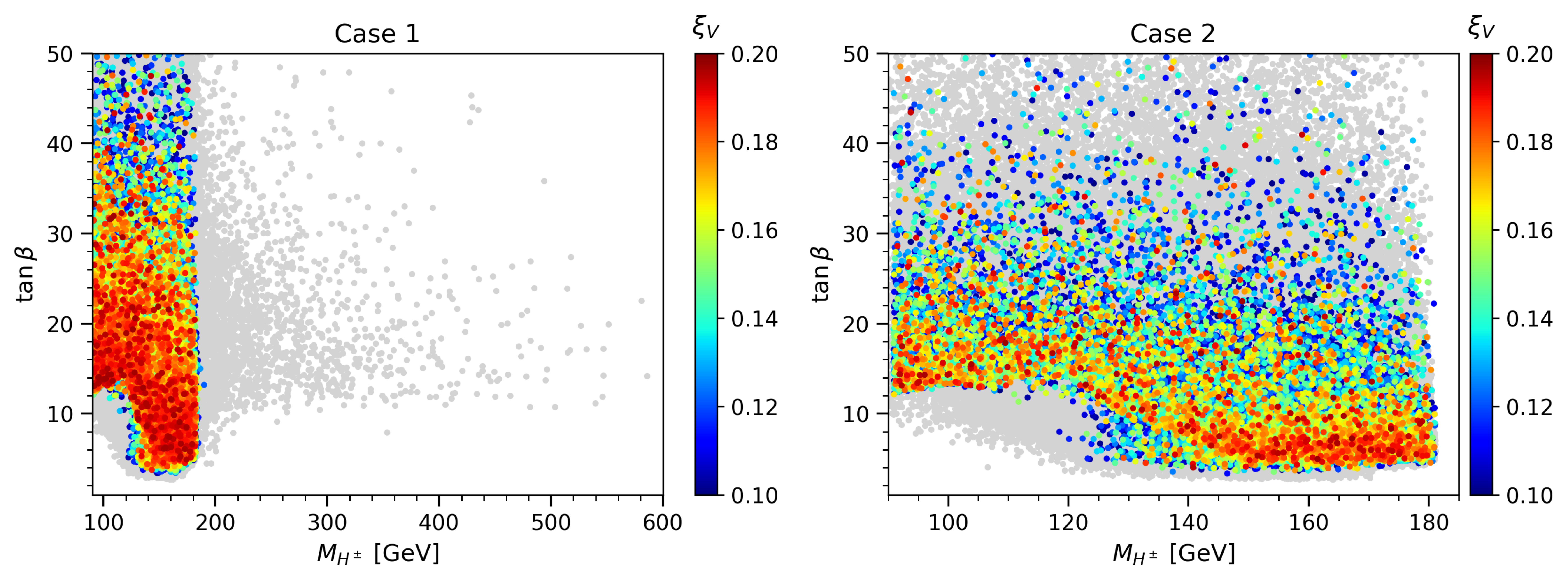}
\caption{\label{fig-tb-mch}%
$\tb$ versus $\mch$, with the same color and layering conventions
as in \autoref{fig-masses}.
The left (right) panel corresponds to Case~1 (Case~2).}
\end{figure}

\autoref{fig-tb-mch} presents the viable parameter space in the
$(\mch,\tb)$ plane. In Case~1, the gray points extend to
charged-Higgs masses well above $300~\text{GeV}$, with a sparse
tail reaching approximately $600~\text{GeV}$.
Large gauge-sector CP violation, however, selects a much lighter
charged Higgs boson: requiring $\xiv>0.1$ yields the approximate
upper bound $\mch\lesssim185~\text{GeV}$.
The situation is different in Case~2, where the viable parameter
space already restricts the charged Higgs mass to
$\mch\lesssim181~\text{GeV}$, and the requirement $\xiv>0.1$
does not further reduce this upper bound.
Consequently, in both cases, large $\xiv$
confines the charged Higgs mass below about $185~\text{GeV}$.

By contrast, the requirement $\xiv>0.1$ constrains $\tb$ only
weakly.
In both cases, no upper bound on $\tb$ appears within the scanned
range, $\tb\le50$, and only a mild lower bound near $\tb\simeq3$
is visible: below it, viable gray points remain, but no colored
points are found.
The points with $\xiv$ close to its maximal value are mostly
concentrated at $\tb\lesssim30$ in Case~1 and $\tb\lesssim20$ in
Case~2, although isolated points persist up to $\tb=50$.

Together with the neutral-scalar mass distributions in
\autoref{fig-masses}, these results establish an important
structural feature of the inverted Type-I C2HDM:
large CP violation in the gauge sector confines the entire
BSM Higgs spectrum to masses below approximately
$185~\text{GeV}$, with the upper edge set by the charged Higgs
mass.

\subsection{Gauge couplings of the BSM scalars}
\label{subsec:cHVV}

\begin{figure}[t]
\centering
\includegraphics[width=\textwidth]{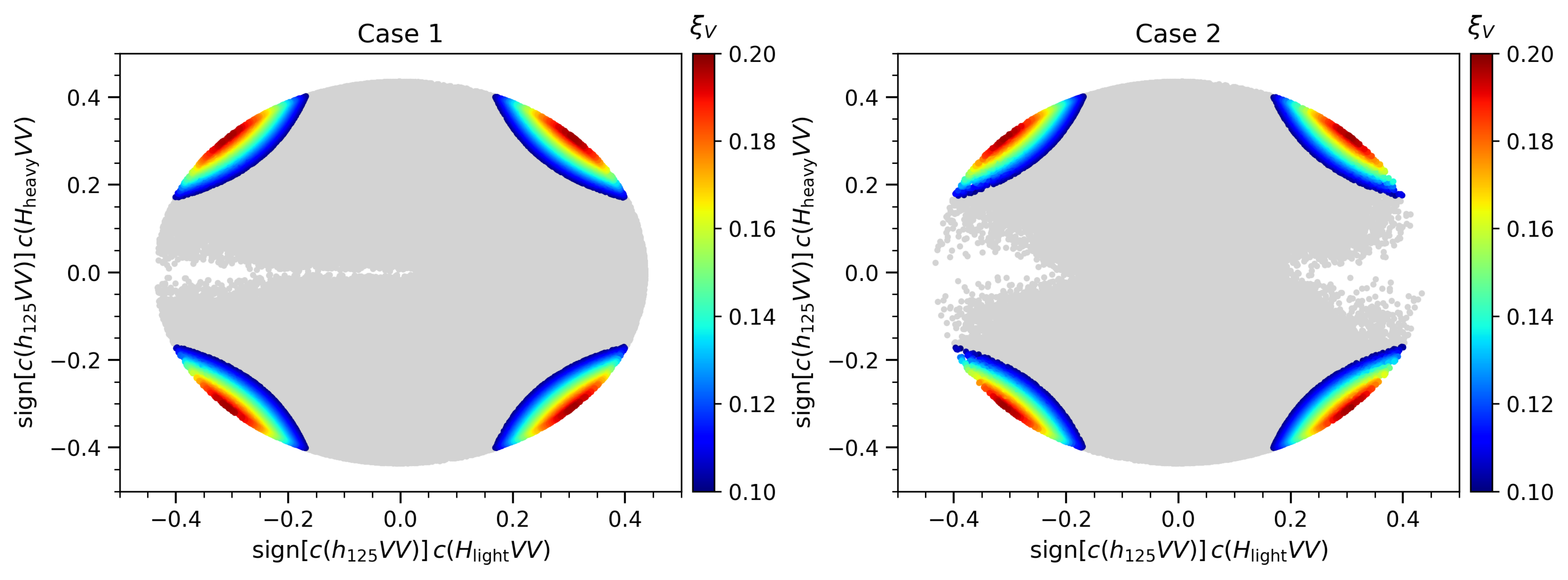}
\caption{\label{fig-cHVV}%
$\operatorname{sign}[c(h_{125}VV)]\times c(H_{\rm heavy}VV)$ versus
$\operatorname{sign}[c(h_{125}VV)]\times c(H_{\rm light}VV)$,
with the same color and layering conventions as in
\autoref{fig-masses}.
The left (right) panel corresponds to Case~1 (Case~2).}
\end{figure}

The gauge couplings of the two neutral BSM scalars provide a
direct view of how large $\xiv$ is realized.
In a CP-conserving 2HDM, one of the two neutral BSM states is CP
odd and therefore does not couple to a pair of gauge bosons at
tree level.
Simultaneously nonzero $VV$ couplings of both neutral BSM scalars
thus signal CP mixing in the neutral Higgs sector.

\autoref{fig-cHVV} shows the gauge couplings of the two neutral
BSM scalars, $c(H_{\rm light}VV)$ and $c(H_{\rm heavy}VV)$, for
the viable parameter points (gray) and for those satisfying
$\xiv>0.1$ (colored).
Since the overall sign of each scalar field is a matter of
convention, we fix it relative to the observed Higgs boson by
multiplying both BSM couplings by
$\operatorname{sign}[c(h_{125}VV)]$.

The most notable feature of \autoref{fig-cHVV} is that requiring
$\xiv>0.1$ forces both neutral BSM scalars to carry substantial
gauge couplings.
The gray points fill the disk
$c^2(H_{\rm light}VV)+c^2(H_{\rm heavy}VV)
=\delta_{H\text{-align}}^2\leq0.19$, of radius $0.436$, whereas
the points with $\xiv>0.1$ form four arc-like regions near its
edge.
As $\xiv$ approaches its maximum, these regions shrink toward the
four equal-magnitude configurations of
\autoref{eq-max-xiv-numbers}, as expected from
Sec.~\ref{subsec:xiV-ceiling}.

\section{CP violation in the Yukawa sector}
\label{sec:yukawa}

We now turn to CP violation in the Yukawa sector, which provides
direct collider probes of the CP properties of the neutral Higgs
bosons.
In Type-I, the CP-even Yukawa modifier $c^e$ is flavor universal,
whereas the CP-odd modifier $c^o$ has the same magnitude for all
fermions but opposite signs for up-type and down-type fermions,
as given in \autoref{eq-cf-typeI}.

To present the distributions of $c^o(H_iu \bar{u})$ versus
$c^e(H_iu \bar{u})$ in what follows, we need a sign convention,
since the overall sign of each neutral mass eigenstate is
arbitrary: the field redefinition $H_i\to-H_i$ reverses the signs
of both its gauge and Yukawa couplings.
We therefore multiply both $c^o(H_iu \bar{u})$ and
$c^e(H_iu \bar{u})$  by
$\operatorname{sign}[c(H_iVV)]$, which amounts to fixing
$c(H_iVV)>0$ for every state.
The sign of the Yukawa couplings relative to $c(H_iVV)$ remains physical: for
$h_{125}$, it controls the interference between the top-quark and
$W$-boson loops in the $h_{125}\to\gamma\gamma$ amplitude.

\begin{figure}[t]
\centering
\includegraphics[width=\textwidth]{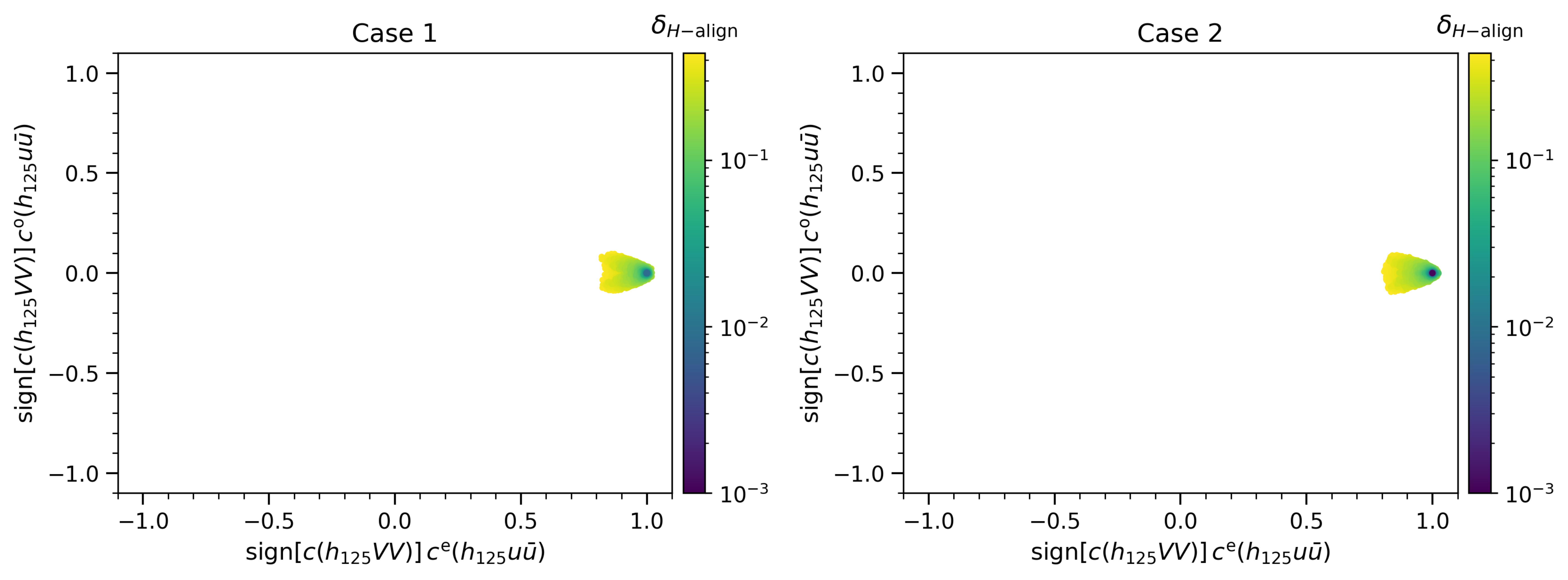}
\caption{\label{fig-co-ce-h125-dHalign}%
$\operatorname{sign}[c(h_{125}VV)]\,c^o(h_{125}u \bar{u})$ versus
$\operatorname{sign}[c(h_{125}VV)]\,c^e(h_{125}u \bar{u})$ for all
viable parameter points in Case~1 (left) and Case~2 (right).
The color denotes $\delta_{H\text{-align}}$, with smaller values
plotted on top.}
\end{figure}

\autoref{fig-co-ce-h125-dHalign} shows the CP-odd versus CP-even
Yukawa couplings of the observed Higgs boson.
In both cases, the viable points occupy a small region around
$\operatorname{sign}[c(h_{125}VV)]\,c^e(h_{125}u \bar{u})\simeq1$
and $c^o(h_{125}u \bar{u})\simeq0$, so that the Yukawa sector of
$h_{125}$ remains strongly SM-like.
After the Higgs precision constraints are imposed through
\code{HiggsSignals}, no viable point has
$\operatorname{sign}[c(h_{125}VV)]\,c^e(h_{125}u \bar{u})<0$.

This behavior is expressed more compactly in terms of the Yukawa
coupling modifier $\kappa_f^{h_{125}}$ and the CP-mixing angle
$\alpha_f^{h_{125}}$ of \autoref{eq-kappa-alpha}, which are the
radial and angular coordinates in \autoref{fig-co-ce-h125-dHalign}.
In Type-I, both $\kappa_f^{h_{125}}$ and
$|\alpha_f^{h_{125}}|$ are common to all fermion flavors, and the
viable parameter space is restricted to
\beq
\label{eq-alpha125-bound}
\left|\alpha_f^{h_{125}}\right|
\lesssim8^\circ ,
\eeq
well below the current direct bounds on $\alpha_t^{h_{125}}$ and
$\alpha_\tau^{h_{125}}$ discussed in Sec.~\ref{sec:scan}.
The overall Yukawa coupling strength is similarly constrained,
\beq
0.80
\lesssim
\kappa_f^{h_{125}}
\lesssim
1.03 .
\eeq

The color coding reveals a second feature: both
$\kappa_f^{h_{125}}$ and $|\alpha_f^{h_{125}}|$ approach their SM
values as the Higgs alignment limit is approached.
To illustrate this approach, we consider points very close to
alignment, with
\beq
\delta_{H\text{-align}}\lesssim10^{-2}
\quad\Longrightarrow\quad
\begin{cases}
\text{Case~1: } \left|\alpha_f^{h_{125}}\right|
\lesssim0.05^\circ, \quad \left|\kappa_f^{h_{125}}-1\right|
\lesssim 5.5 \times 10^{-4},\\
\text{Case~2: } \left|\alpha_f^{h_{125}}\right|
\lesssim 0.12^\circ, \quad \left|\kappa_f^{h_{125}}-1\right|
\lesssim 2.4 \times 10^{-3}.
\end{cases}
\eeq
Compared with $|\alpha_f^{h_{125}}|\lesssim8^\circ$ over the full
viable parameter space, the bound on the Yukawa CP-mixing angle
tightens by about two orders of magnitude.
Improved measurements of the $h_{125}VV$ coupling, which reduce
$\delta_{H\text{-align}}$, will therefore strongly restrict
Yukawa-sector CP violation in the observed Higgs boson.

\begin{figure}[t]
\centering
\includegraphics[width=\textwidth]{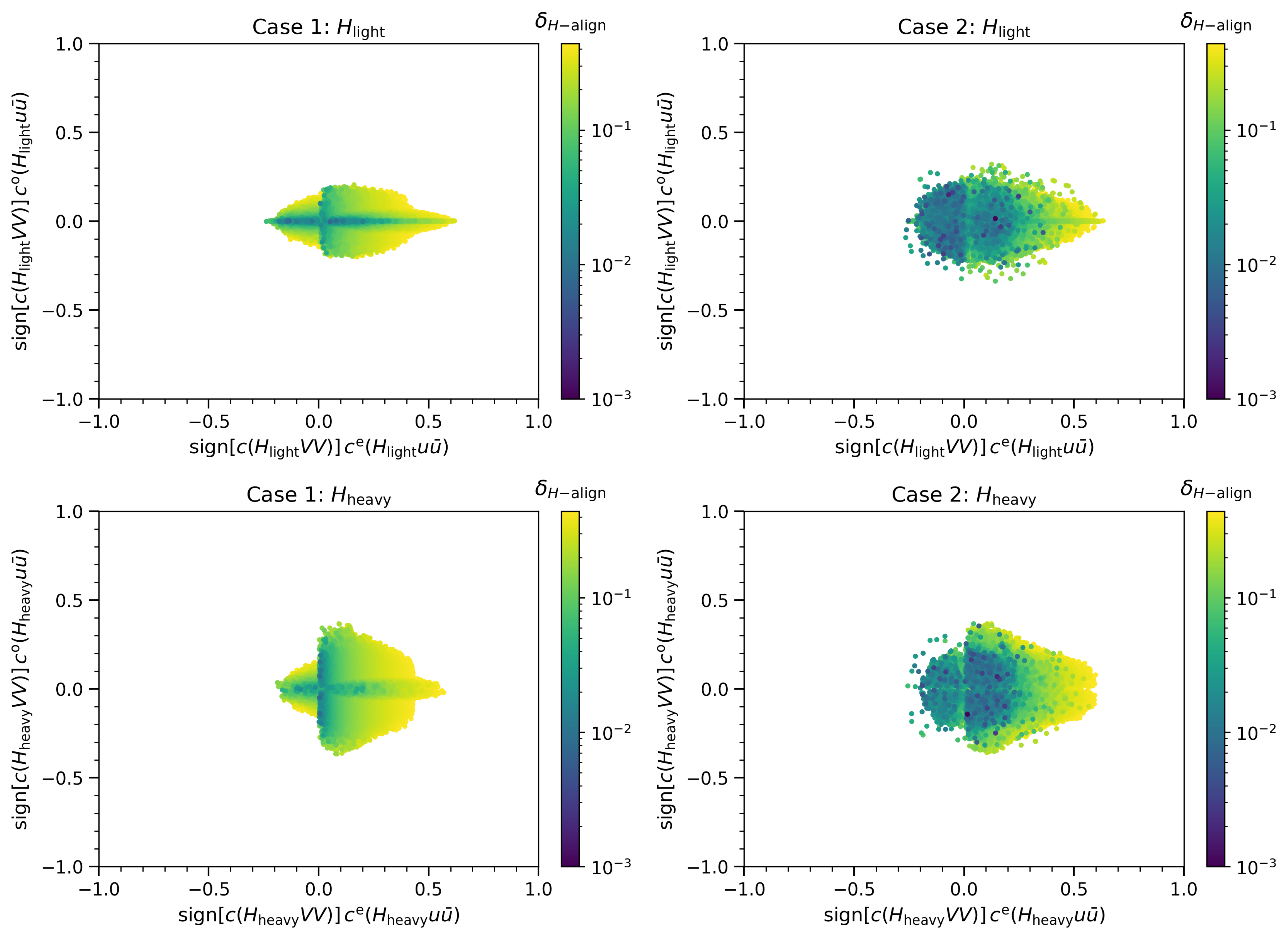}
\caption{\label{fig-co-ce-Hn-dHalign}%
$\operatorname{sign}[c(H_nVV)]\,c^o(H_nu\bar u)$ versus
$\operatorname{sign}[c(H_nVV)]\,c^e(H_nu\bar u)$ for all viable
parameter points, for $H_n=H_{\rm light}$ (upper) and
$H_{\rm heavy}$ (lower) in Case~1 (left) and Case~2 (right).
The color denotes $\delta_{H\text{-align}}$.
Points with smaller $\delta_{H\text{-align}}$ are plotted on top.}
\end{figure}

\autoref{fig-co-ce-Hn-dHalign} shows the corresponding Yukawa
couplings of the two neutral BSM Higgs bosons, each referred to
its own gauge coupling through $\operatorname{sign}[c(H_nVV)]$.
The overall distributions in the $(c^e,c^o)$ plane are similar in
Case~1 and Case~2, but a clear difference emerges for the viable
points close to Higgs alignment.

In Case~1, the near-aligned points ($\delta_{H\text{-align}}\ll1$)
form a cross-shaped structure along the two coordinate axes for
both $H_{\rm light}$ and $H_{\rm heavy}$.
This reflects the two CP-conserving limits of Case~1:
$H_{\rm light}$ CP even and $H_{\rm heavy}$ CP odd, or vice versa.
Case~2 behaves qualitatively differently: the near-aligned points
populate a compact two-dimensional region around the origin for
both BSM states, with the CP-even and CP-odd Yukawa components
simultaneously nonzero.
A sizable CP-mixing angle can therefore persist in the BSM Yukawa
couplings even when the observed Higgs boson lies very close to
the alignment limit.

This feature does not contradict the restoration of CP conservation in the
exact alignment limit.
One branch of the alignment conditions in Case~2 is
$\alpha_3=\pm\pi/2$ and $\beta-\alpha_1=\mp\pi/2$, for which
\beq
\label{eq-T-align-case2}
\mathbf{T}^T
\big|_{\alpha_3=\pm\frac{\pi}{2},\,
          \beta-\alpha_1=\mp\frac{\pi}{2}}
=
\begin{pmatrix}
0 & \pm c_{\alpha_2} & s_{\alpha_2} \\
0 & -s_{\alpha_2} & \pm c_{\alpha_2} \\
1 & 0 & 0
\end{pmatrix}.
\eeq
Along this alignment branch, the $R_2$--$I_2$ entry of the
Higgs-basis mass-squared matrix $\mathcal{M}_{\rm HB}^2$ reads
\beq
(\mathcal{M}_{\rm HB}^2)_{R_2I_2}
\big|_{\alpha_3=\pm\frac{\pi}{2},\,
          \beta-\alpha_1=\mp\frac{\pi}{2}}
=
\pm c_{\alpha_2}s_{\alpha_2}
\left(
M_{H_{\rm light}}^2-M_{H_{\rm heavy}}^2
\right),
\eeq
which must vanish in the exact alignment limit.
For a nondegenerate BSM pair, this requires $\alpha_2=0$ or
$\pm\pi/2$, so that the two BSM states become CP eigenstates.

However, exact alignment corresponds to a measure-zero subset
of the parameter space and is therefore not expected to be
realized in a finite random scan. The points in
\autoref{fig-co-ce-Hn-dHalign} thus lie near alignment rather
than exactly at it.
Slightly away from exact alignment, the $R_2$--$I_2$ mixing is
approximately governed by
\beq
\label{eq-alpha2-amplification}
\tan 2\alpha_2
\simeq
\frac{
2(\mathcal{M}_{\rm HB}^2)_{R_2I_2}
}{
(\mathcal{M}_{\rm HB}^2)_{I_2I_2}
-
(\mathcal{M}_{\rm HB}^2)_{R_2R_2}
}
\;\propto\;
\frac{
v^2\,\operatorname{Im}\lambda_5
}{
M_{H_{\rm heavy}}^2-M_{H_{\rm light}}^2
},
\eeq
up to factors depending on $\beta$.
The scalar--pseudoscalar mixing is therefore controlled not only by
$\operatorname{Im}\lambda_5$ but also by the mass splitting between
the two BSM states.
A nearly degenerate BSM pair can sustain a substantial
scalar--pseudoscalar admixture, keeping $\alpha_2$ away from its
CP-conserving values of $0$ and $\pm\pi/2$, even when
$\operatorname{Im}\lambda_5$ is small.
Such near-degeneracy is far more common in Case~2, where both BSM
scalars lie below $125\,\text{GeV}$, than in Case~1, where they lie
on opposite sides of the observed state.
This explains the pattern in \autoref{fig-co-ce-Hn-dHalign}: in
Case~2, the CP-even and CP-odd components of the BSM Yukawa
couplings remain comparable even for
$\delta_{H\text{-align}}\lesssim10^{-2}$, yielding large Yukawa
CP-mixing angles $\alpha_f^{H_n}$, in sharp contrast to Case~1.

Beyond this near-alignment behavior,
\autoref{fig-co-ce-Hn-dHalign} reveals a relation between the CP
composition and the overall strength of the BSM Yukawa couplings.
In both cases and for both BSM states, $\kappa_f^{H_n}$ reaches
its maximum of about $0.6$ for nearly CP-even couplings,
$\alpha_f^{H_n}\simeq0$.
For near-maximal Yukawa CP mixing, $|\alpha_f^{H_n}|\simeq45^\circ$,
$\kappa_f^{H_{\rm light}}$ and $\kappa_f^{H_{\rm heavy}}$ reach at
most about $0.3$ and $0.4$, respectively.
Nonetheless, $\kappa_f^{H_n}$ can be arbitrarily small over the
entire range of CP-mixing angles, so that sizable Yukawa CP mixing
does not by itself imply a large Yukawa-mediated production or
decay rate, which we examine in the next section.

\section{Collider phenomenology at the HL-LHC}
\label{sec:collider}

Sections~\ref{sec:largeCPV} and \ref{sec:yukawa} established that,
in the large $\xiv$ parameter space, the two neutral BSM scalars and
the charged Higgs boson all have masses below about
$185\,\text{GeV}$, and that their Yukawa couplings carry sizable CP
mixing.
We now examine whether these states are observable at the HL-LHC.

\subsection{Total widths and branching ratios}
\label{subsec:BR}

We first present the total widths of the neutral scalars in the
$\xiv>0.1$ parameter space:
\beq
\begin{aligned}
\text{Case~1}: \quad
&\Gamma_\text{tot}(H_\text{light})
&&\in [0.0344,\, 1.06] \,\text{MeV},\\
&\Gamma_\text{tot}(h_{125})
&&\in [2.90,\, 3.64] \,\text{MeV}, \\
&\Gamma_\text{tot}(H_\text{heavy})
&&\in [0.114,\, 80.2] \,\text{MeV};
\end{aligned}
\eeq
\beq
\begin{aligned}
\text{Case~2}: \quad
&\Gamma_\text{tot}(H_\text{light})
&&\in [0.0332,\, 1.12] \,\text{MeV},\\
&\Gamma_\text{tot}(H_\text{heavy})
&&\in [0.0745,\, 1.06] \,\text{MeV}, \\
&\Gamma_\text{tot}(h_{125})
&&\in [2.81,\, 3.89] \,\text{MeV}.
\end{aligned}
\eeq
All BSM states are therefore narrow, with widths below about
$80\,\text{MeV}$, far below the experimental mass resolution at the
LHC and even at future $e^+e^-$ colliders.
In addition, $\Gamma_\text{tot}(h_{125})$ lies below the SM value of
about $4.1\,\text{MeV}$ in both cases, since no additional decay
channels are open and its couplings are at most SM-like.

\begin{figure}[t]
\centering
\includegraphics[width=0.6\textwidth]{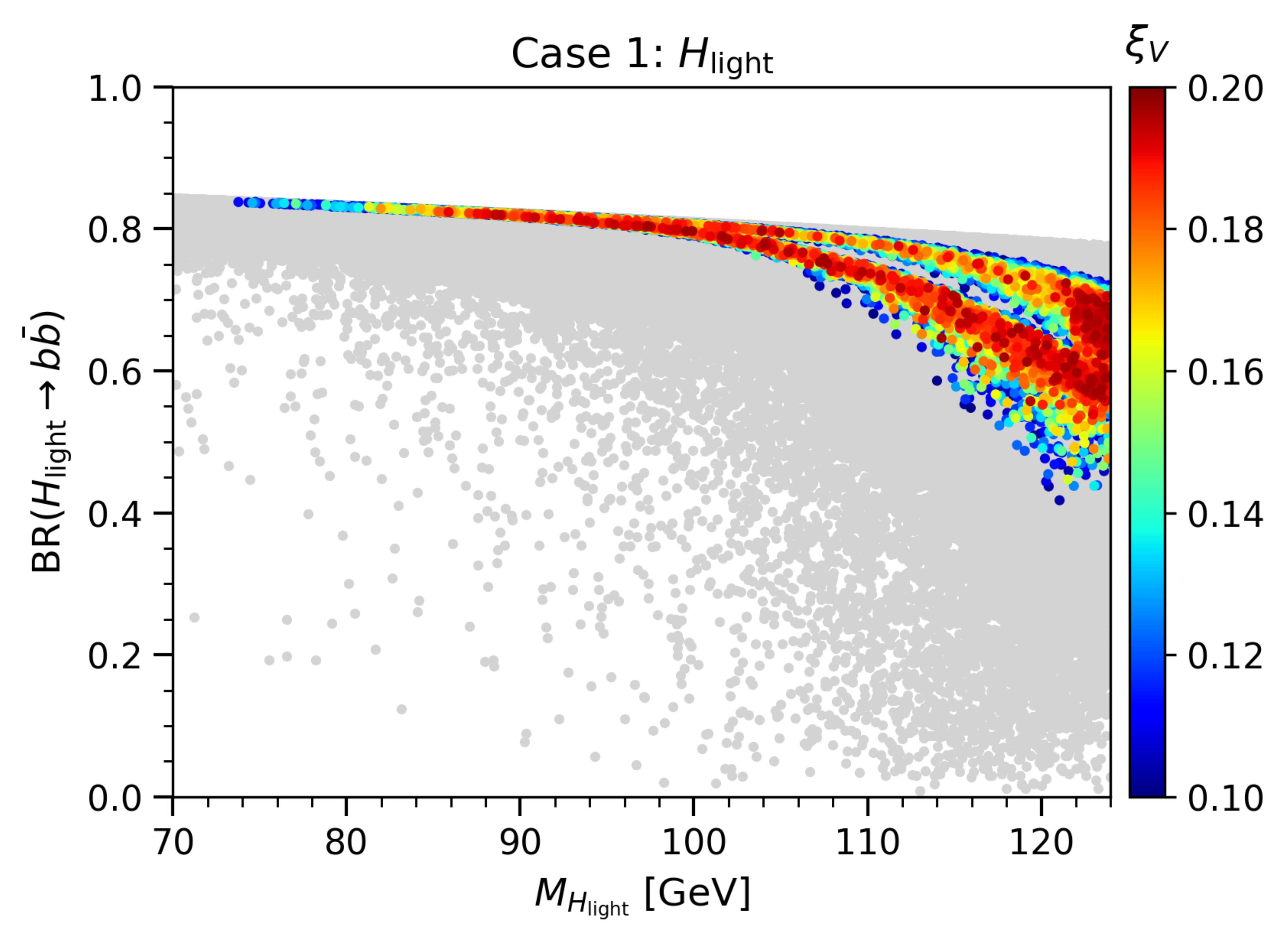}
\caption{\label{fig-BR-illustrative}%
$\text{BR}(H_\text{light}\to b\bar b)$ versus $M_{H_\text{light}}$
in Case~1.
Gray points satisfy constraints (i)--(iv); colored points
additionally satisfy $\xiv>0.1$, with the color denoting $\xiv$.}
\end{figure}

The next question is whether the branching ratios of the BSM
scalars are predicted sharply enough to guide a search strategy.
As \autoref{fig-BR-illustrative} illustrates, they are not over the
full viable sample (gray points), where they are widely scattered,
but the points with $\xiv>0.1$ collapse onto a narrow band, which
broadens only as $M_{H_\text{light}}$ approaches $125\,\text{GeV}$.
The residual spread within the band is driven by the range of
$\tb$ permitted at $\xiv>0.1$ (\autoref{fig-tb-mch}).
In what follows, we therefore present branching ratios for the
$\xiv>0.1$ sample only.

\begin{figure}[t]
\centering
\includegraphics[width=\textwidth]{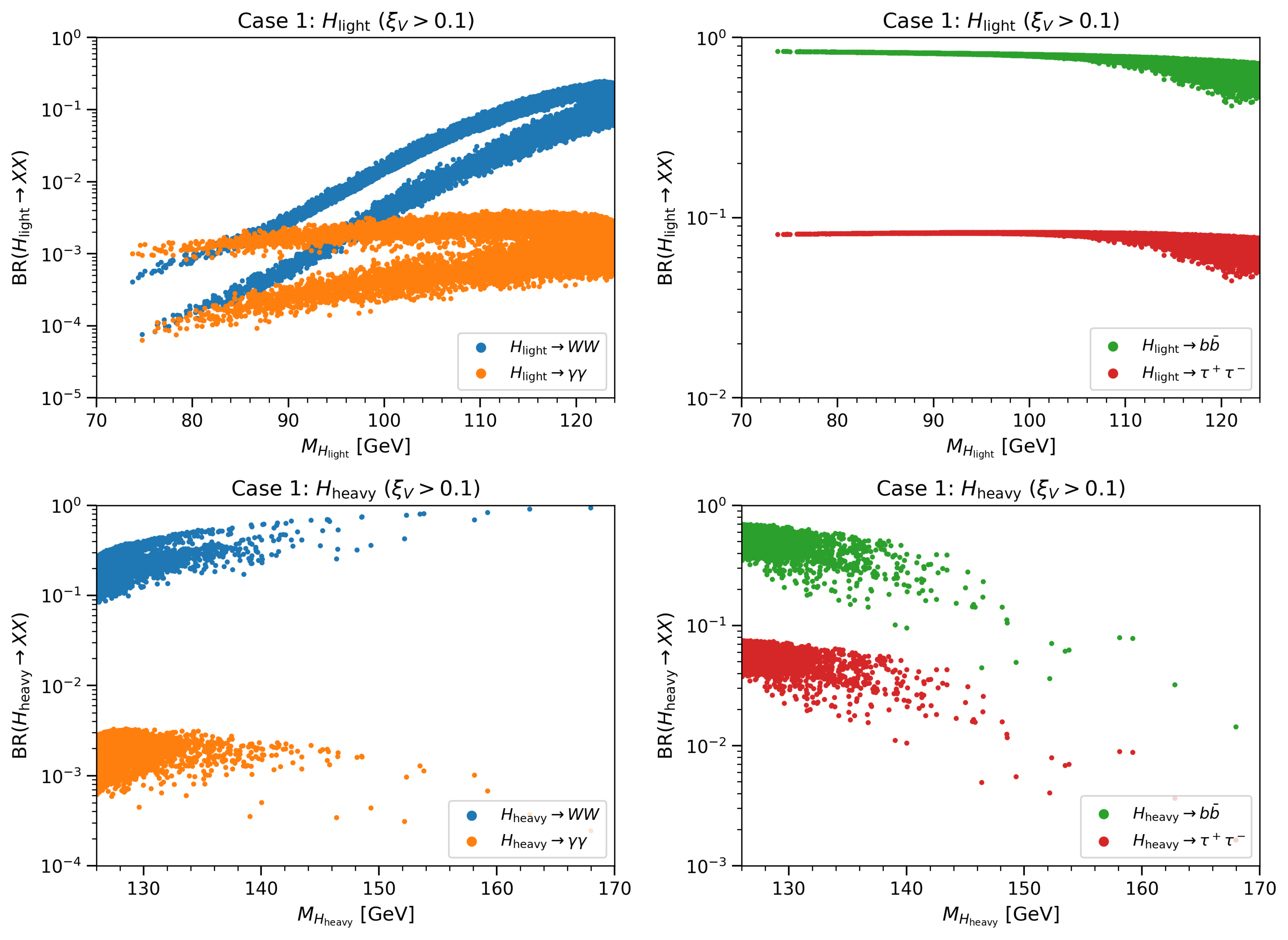}
\caption{\label{fig-BR-case1}%
Branching ratios of the neutral BSM scalars in Case~1 for the
parameter points with $\xiv>0.1$.
The upper (lower) panels show $H_\text{light}$ ($H_\text{heavy}$);
the left (right) panels show the bosonic (fermionic) decay modes.
The $gg$ mode is omitted for clarity, since it overlaps with the
$WW$ mode.}
\end{figure}

\autoref{fig-BR-case1} presents the branching ratios of the
neutral BSM Higgs bosons as functions of $M_{H_n}$ in Case~1.
Over the $\xiv>0.1$ sample, $H_\text{light}$ decays dominantly into
$b\bar b$, with a branching ratio between $0.418$ and $0.838$,
followed by $WW$, between $7.59\times10^{-5}$ and $0.248$.
The detailed values depend on $M_{H_\text{light}}$.
For $M_{H_\text{light}}\lesssim100\,\text{GeV}$,
$\text{BR}(H_\text{light}\to b\bar b)\simeq0.8$, close to the value
of $0.791$ for a hypothetical SM Higgs boson of mass
$100\,\text{GeV}$.
As $M_{H_\text{light}}$ approaches $125\,\text{GeV}$, the $b\bar b$
branching ratio falls to about $0.4$, while the $WW$ mode grows
correspondingly.

The other important fermionic mode is $\tau^+\tau^-$, with a
branching ratio between $0.0447$ and $0.0830$.
The $\tau^+\tau^-$ and $b\bar b$ modes are not independent: in
Type-I, the Yukawa coupling modifiers are flavor universal up to
the sign of $c^o$, so that
\beq
\label{eq-BR-ratio}
\frac{\text{BR}(H_n\to\tau^+\tau^-)}{\text{BR}(H_n\to b\bar b)}
\simeq \frac{m_\tau^2}{3\overline{m}_b^2} \simeq 0.1 ,
\eeq
independently of the mixing angles and of the CP structure.
A measurement in either channel therefore determines the other.

The $\gamma\gamma$ channel, which provides the cleanest and
highest-resolution signal in Higgs searches, shows the largest
variation, with branching ratios from $6.33\times10^{-5}$ to
$4.00\times10^{-3}$.
Notably, most $\xiv>0.1$ points predict
$\text{BR}(H_\text{light}\to\gamma\gamma)$ \emph{below} the SM value
for a $125\,\text{GeV}$ Higgs boson, $2.27\times10^{-3}$.

For $H_\text{heavy}$ in Case~1, the $b\bar b$ mode dominates over
roughly $80\%$ of the $\xiv>0.1$ sample.
The $WW$ mode is substantial but generally subdominant, becoming
dominant only for the heaviest $H_\text{heavy}$.
The $\gamma\gamma$ branching ratio ranges from about
$4\times10^{-4}$ to $3\times10^{-3}$.

\begin{figure}[t]
\centering
\includegraphics[width=\textwidth]{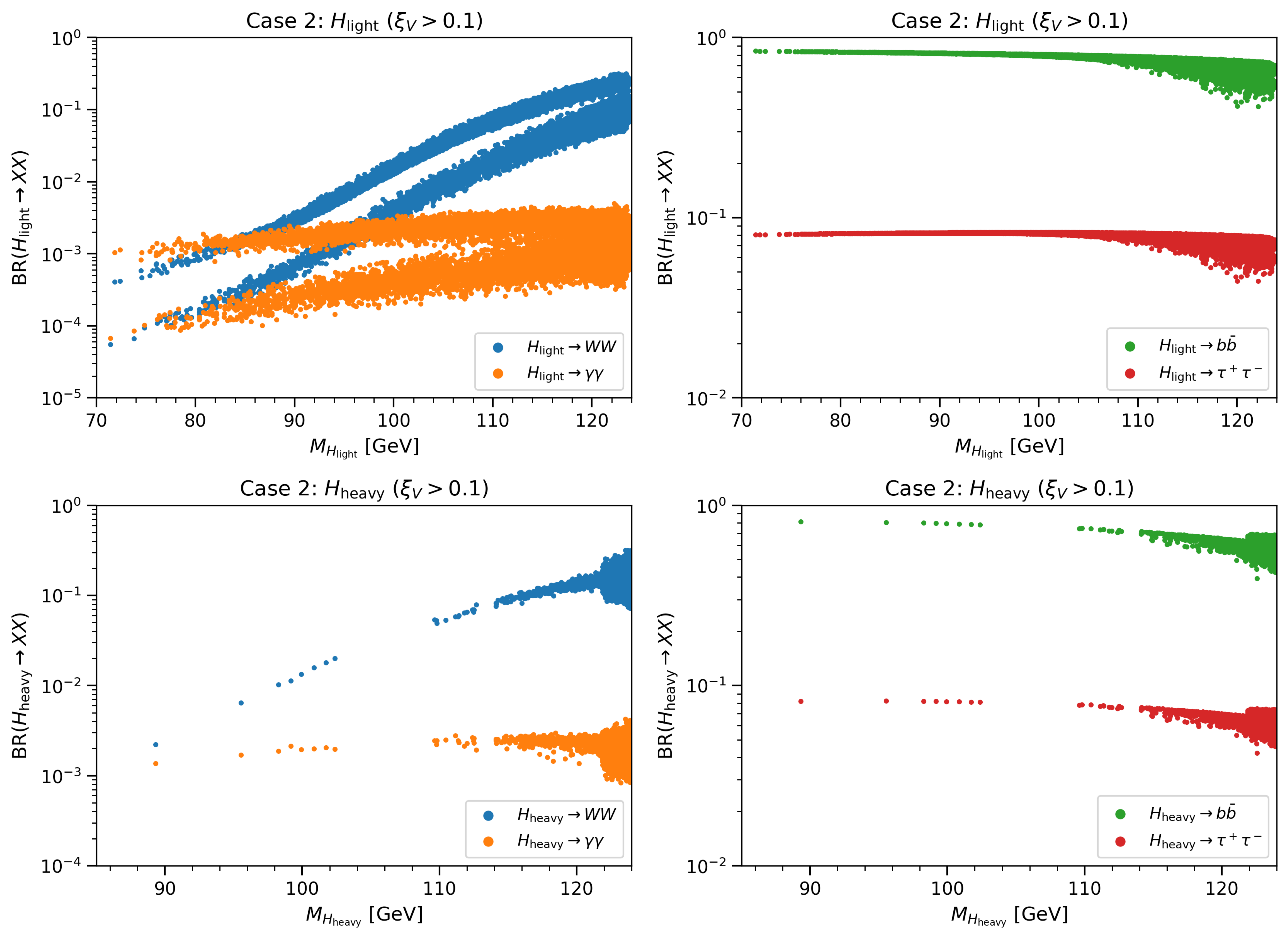}
\caption{\label{fig-BR-case2}%
Same as \autoref{fig-BR-case1}, but for Case~2.}
\end{figure}

\autoref{fig-BR-case2} presents the corresponding branching ratios
in Case~2.
Those of $H_\text{light}$ closely resemble the Case~1 results, as
expected, since $H_\text{light}$ occupies almost the same mass range
in both cases.
The $H_\text{heavy}$ panels, however, differ qualitatively:
\beq
\text{Case~2:}\quad
\begin{cases}
\text{BR}(H_\text{heavy}\to b\bar b) \in [0.394,\,0.812], \\
\text{BR}(H_\text{heavy}\to WW)  \in [2.21\times10^{-3},\,0.319], \\
\text{BR}(H_\text{heavy}\to\gamma\gamma)  \in [8.37\times10^{-4},\,4.27\times10^{-3}].
\end{cases}
\eeq
As shown in \autoref{fig-masses}, most $\xiv>0.1$ points in this
case have $M_{H_\text{heavy}}\gtrsim110\,\text{GeV}$, rising to
$\gtrsim122\,\text{GeV}$ at maximal $\xiv$.
$H_\text{heavy}$ is therefore nearly degenerate with $h_{125}$ and
inherits branching ratios close to those of the observed state,
with $b\bar b$ dominant, followed by $WW$.
This near-degeneracy is the defining experimental challenge of
Case~2: the two states are difficult to resolve in any channel
whose mass resolution exceeds a few GeV.

\subsection{Production cross sections}
\label{subsec:production}

We now turn to the production cross sections of the neutral BSM
scalars at the $14\,\text{TeV}$ LHC in four channels: gluon fusion
($gg\to H_n$), vector boson fusion (VBF), and associated production
with a $Z$ boson ($ZH_n$) or a top-quark pair ($t\bar tH_n$).
We do not list $W^\pm H_n$ separately: since the $H_nW^+W^-$ and
$H_nZZ$ couplings carry the same modifier $c(H_nVV)$, the ratio
$\sigma(W^\pm H_n)/\sigma(ZH_n)$ retains its SM value of about $1.5$
at $\sqrt{s}=14\,\text{TeV}$, and $ZH_n$ provides the cleaner tag
through $Z\to\ell^+\ell^-$.

We evaluate the cross sections with \code{ScannerS}.
For gluon fusion, \code{ScannerS} interpolates tabulated cross
sections obtained with \code{SusHi} at NNLO in QCD, including the
CP-even and CP-odd top- and bottom-Yukawa contributions separately
according to the corresponding C2HDM couplings.
The VBF, $ZH_n$, and $t\bar tH_n$ rates are obtained by rescaling
the reference cross sections with the relevant reduced couplings:
the $H_nVV$ coupling for VBF and $ZH_n$, and the CP-even and
CP-odd Yukawa couplings for $t\bar tH_n$.

\begin{table}[t]
\caption{\label{tab-xsec}%
Ranges of the production cross sections, in pb, of the neutral BSM
scalars $H_n$ ($n=\text{light},\text{heavy}$) at the $14\,\text{TeV}$
LHC over the $\xiv>0.1$ parameter space.
The corresponding SM values for a $125\,\text{GeV}$ Higgs boson are
$54.72\,\text{pb}$ (ggF), $4.260\,\text{pb}$ (VBF),
$0.981\,\text{pb}$ ($ZH$), and $0.613\,\text{pb}$ ($t\bar tH$).}
\begin{ruledtabular}
\begin{tabular}{llcccc}
& & $gg\to H_n$ & VBF & $ZH_n$ & $t\bar tH_n$ \\
\hline
\multirow{2}{*}{$H_2=h_{125}$}
& $H_\text{light}$
& $[0.950,\,31.0]$
& $[0.126,\,0.913]$
& $[0.0299,\,0.399]$
& $[0.0122,\,0.602]$ \\
& $H_\text{heavy}$
& $[0.231,\,16.0]$
& $[0.0829,\,0.686]$
& $[0.00727,\,0.161]$
& $[0.00160,\,0.177]$ \\
\hline
\multirow{2}{*}{$H_3=h_{125}$}
& $H_\text{light}$
& $[0.910,\,28.5]$
& $[0.124,\,0.832]$
& $[0.0298,\,0.375]$
& $[0.0103,\,0.554]$ \\
& $H_\text{heavy}$
& $[1.92,\,18.2]$
& $[0.125,\,0.710]$
& $[0.0309,\,0.198]$
& $[0.0163,\,0.188]$ \\
\end{tabular}
\end{ruledtabular}
\end{table}

The four production modes fall into two groups of different
origin: $gg\to H_n$ and $t\bar tH_n$ proceed through the Yukawa
couplings, whereas VBF and $ZH_n$ proceed through the gauge
coupling $c(H_nVV)$.
Over the full viable sample, each of the four cross sections varies
by three to four orders of magnitude, and requiring $\xiv>0.1$
narrows them dramatically; $\sigma(gg\to H_\text{light})$, for
example, then varies by only a factor of about $30$ in both cases.
The resulting ranges are collected in \autoref{tab-xsec}.
The $\xiv>0.1$ requirement also raises the lower edges of these ranges to
values of phenomenological interest: $\sigma(gg\to H_n)$, for
instance, never falls below $0.23\,\text{pb}$.
For the gauge-induced channels, such a floor follows from the sum
rule, as shown below, whereas for the Yukawa-induced channels it is
a feature of the sampled parameter space.

\begin{figure}[t]
\centering
\includegraphics[width=\textwidth]{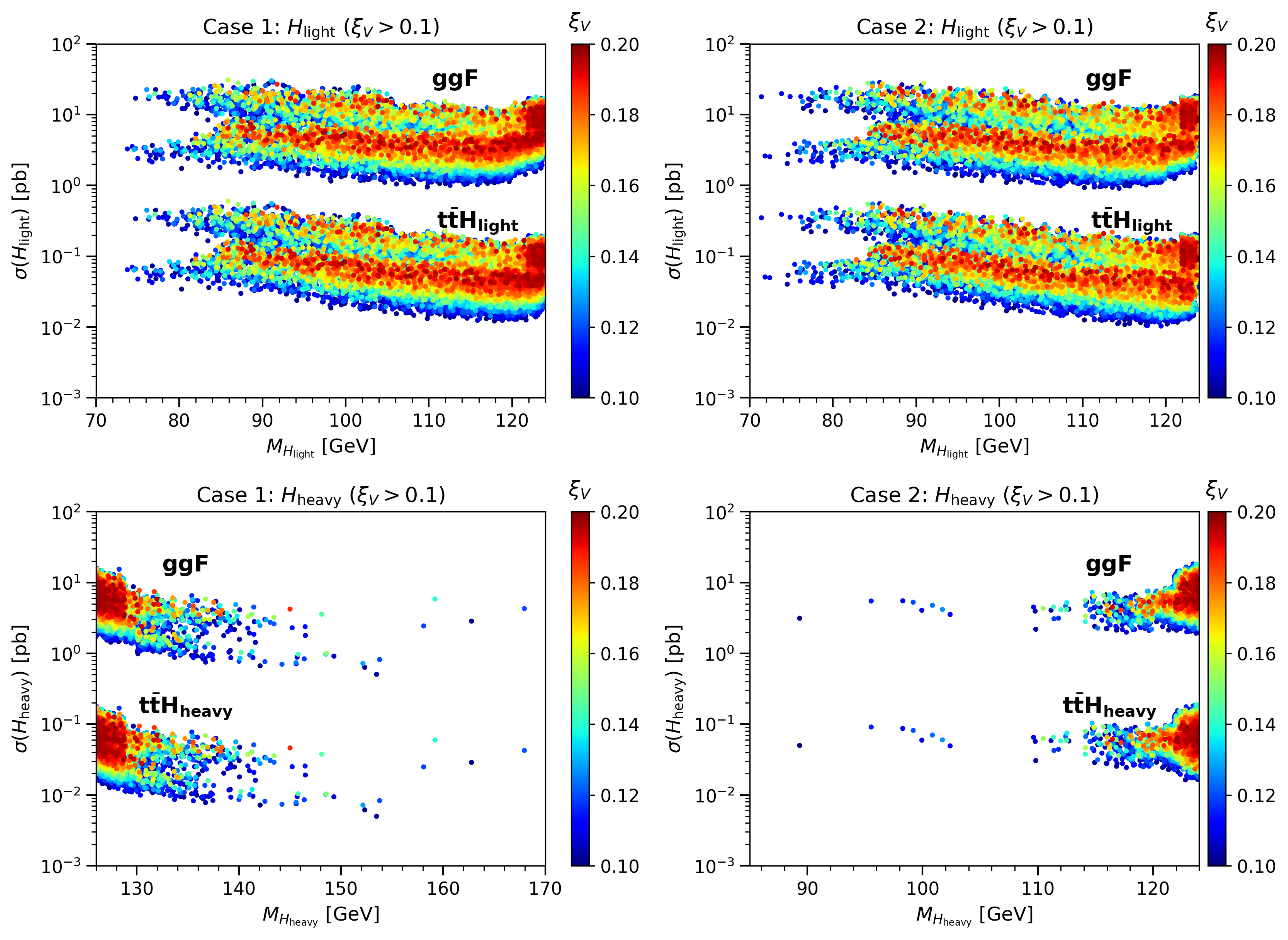}
\caption{\label{fig-xsec-ggF-ttH}%
Production cross sections of the neutral BSM Higgs bosons at the
$14\,\text{TeV}$ LHC in the $gg\to H_n$ and $pp\to t\bar{t}H_n$
channels for the parameter points with $\xiv>0.1$.
The left (right) panels are for Case~1 (Case~2); the upper (lower)
panels are for $H_\text{light}$ ($H_\text{heavy}$).
The color denotes $\xiv$.}
\end{figure}

\autoref{fig-xsec-ggF-ttH} shows the two Yukawa-induced production
cross sections.
Gluon fusion is by far the larger, reaching at most about
$31\,\text{pb}$, for $H_\text{light}$ in Case~1, whereas
$\sigma(t\bar tH_n)$ stays below $0.6\,\text{pb}$ throughout.
Both are suppressed by a factor of a few relative to the SM rates
for a scalar of the same mass, consistent with the ceiling
$\kappa_f^{H_n}\lesssim0.6$ found in Sec.~\ref{sec:yukawa}; in
Type-I, this ceiling originates in the $1/\tb$ suppression common
to all BSM Yukawa couplings.
Both rates fall with increasing BSM mass as the parton luminosities
decrease; for $t\bar tH_n$, the shrinking phase space of the
three-body final state contributes as well.

The color coding of $\xiv$ reveals a further feature.
In all four panels, the points with the largest values,
$\xiv\simeq0.197$, cluster at the BSM masses closest to
$125\,\text{GeV}$, that is, where the scalar spectrum is most
compressed, and they predict both cross sections in the upper part
of their ranges, although not at the maximum.
Strong CP violation therefore comes with substantial production
rates.
The accompanying compression of the spectrum is the price:
exploiting these rates at the HL-LHC requires separating $H_n$ from
$h_{125}$, and hence a mass resolution comparable to their
splitting of a few GeV.

The $t\bar tH_n$ channel deserves particular attention, since it is
the production mode through which the top-quark CP-mixing angle
$\alpha_t^{H_n}$ would be measured.
For $H_\text{light}$, the maximal cross sections are close to the
SM value of $0.613\,\text{pb}$ in both cases, but most of the
$\xiv>0.1$ parameter space predicts substantially smaller values,
down to about $0.01\,\text{pb}$, roughly fifty times below the SM
value.
For $H_\text{heavy}$, the cross sections are further reduced in
both cases.
Given these rates and the additional cost of reconstructing the
$t\bar t$ system, a direct determination of $\alpha_t^{H_n}$ at the
HL-LHC appears out of reach over most of the $\xiv>0.1$ parameter
space.

The measurement of $\alpha_\tau^{H_n}$ through the $\tau$
decay-plane correlation is more promising, because the correlation
depends only on the $H_n\tau^+\tau^-$ vertex and is therefore
independent of the production mode.
Combining the gluon-fusion rates of \autoref{tab-xsec} with
$\text{BR}(H_n\to\tau^+\tau^-)$ gives $\sigma\times\text{BR}$ between
$10^{-2}$ and about $3\,\text{pb}$, that is, up to a few times
$10^{6}$ produced $\tau^+\tau^-$ pairs per $\text{ab}^{-1}$.
The compression of the neutral BSM spectrum at large $\xiv$ cuts
both ways.
It enhances the rate: in both cases, the largest-$\xiv$ points have
$M_{H_\text{heavy}}$ closest to $125\,\text{GeV}$, where the
gluon-fusion cross section is among the largest in the sample.
At the same time, $H_n$ then lies within a few GeV of $h_{125}$ and
cannot be resolved in the $\tau^+\tau^-$ channel.
In this near-degenerate regime, the decay-plane correlation
measured for the $125\,\text{GeV}$ resonance would receive an
incoherent contribution from $H_n$, shifting the apparent
CP-mixing angle away from that of $h_{125}$ alone.
Quantifying this effect requires a dedicated study, which we leave
for future work.

For the gauge-induced channels, we present the cross sections for
$\xiv>0.1$ in \autoref{tab-xsec} without a corresponding figure.
Unlike the Yukawa-induced rates, which depend on the two
independent modifiers $c^e$ and $c^o$, the gauge-induced ones are
fixed by the single factor $c^2(H_nVV)$ multiplying the SM cross
section at the same mass, so the ranges in the table carry the full
information.
In particular, the ratio $\sigma_{\rm VBF}/\sigma(ZH_n)$ equals its
SM value at the same mass for every parameter point, so VBF always
dominates.

The same factor $c^2(H_nVV)$ caps both rates, which reach at most
$\sigma_{\rm VBF}\simeq1\,\text{pb}$ and
$\sigma(ZH_n)\simeq0.4\,\text{pb}$.
The sum rule of \autoref{eq-ci-T} limits the gauge coupling
available to each BSM scalar,
\beq
c^2(H_nVV)\le1-c^2(h_{125}VV)=\delta_{H\text{-align}}^2\le0.19,
\eeq
so that both gauge-induced modes are suppressed by at least a
factor of five relative to a SM Higgs boson of the same mass.

The same coupling also sets a lower bound on the rates.
Since $\xiv=27\prod_i c^2(H_iVV)$ and the three squared couplings
sum to unity, a nonzero $\xiv$ forces every individual coupling
away from zero,
\beq
\label{eq-cVV-floor}
c^2(H_nVV) > 0.015
\qquad \text{for } \xiv>0.1 .
\eeq
VBF and $ZH_n$ therefore carry a guaranteed minimum rate throughout
the $\xiv>0.1$ parameter space.
The Yukawa-induced channels have no such intrinsic floor: as shown
in Sec.~\ref{sec:yukawa}, the BSM Yukawa couplings scale as
$1/\tb$ and become arbitrarily small at large $\tb$.
The lower edges of $\sigma(gg\to H_n)$ and $\sigma(t\bar tH_n)$ in
\autoref{tab-xsec} therefore reflect our scan range,
$\tb\le50$, rather than a physical bound.

\subsection{The most promising channels}
\label{subsec:promising}

\begin{figure}[t]
\centering
\includegraphics[width=\textwidth]{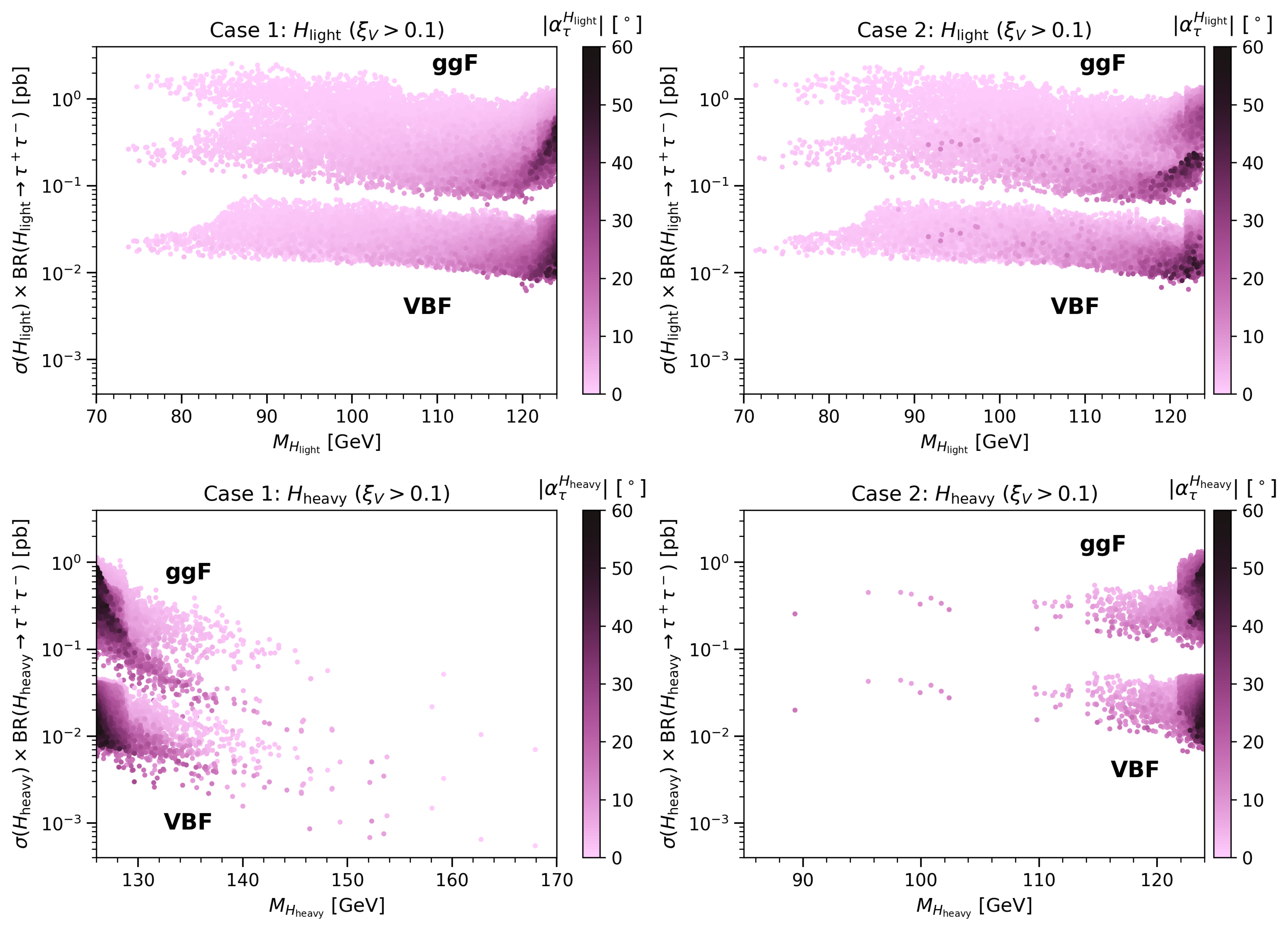}
\caption{\label{fig-sigmaBR-tautau}%
$\sigma(pp\to H_n)\times\text{BR}(H_n\to\tau^+\tau^-)$ at the
$14\,\text{TeV}$ LHC for the parameter points with $\xiv>0.1$, for
gluon fusion (upper band in each panel) and VBF
(lower band).
The left (right) panels are for Case~1 (Case~2); the upper (lower)
panels are for $H_\text{light}$ ($H_\text{heavy}$).
The color denotes the CP-mixing angle $|\alpha_\tau^{H_n}|$ in
degrees.}
\end{figure}

Collecting the results of this section, one channel emerges as the
most promising probe of CP violation in the Yukawa sector.
The CP-mixing angle of $h_{125}$ is at most about $8^\circ$, the
$t\bar tH_n$ production rate is too small to measure
$\alpha_t^{H_n}$ over most of the $\xiv>0.1$ parameter space, and
the $b\bar b$ final state carries no practical CP information,
which leaves the $\tau$ decay-plane correlation of the BSM scalars
$H_n$.
We therefore show in \autoref{fig-sigmaBR-tautau} the rate
$\sigma\times\text{BR}(H_n\to\tau^+\tau^-)$ for gluon fusion and VBF,
the two production modes combined in the measurements of
$\alpha_\tau^{h_{125}}$~\cite{CMS:2021sdq,ATLAS:2022akr}.
Gluon fusion dominates throughout, exceeding VBF by a factor of
about 10 to 30, and reaches $\sigma\times\text{BR}\simeq2\,\text{pb}$
at the lightest masses, comparable to the SM rate for
$h_{125}\to\tau^+\tau^-$.

The color coding of $|\alpha_\tau^{H_n}|$ addresses whether large
CP mixing in the BSM Yukawa couplings can coexist with a measurable
rate.
In all four panels, the points with sizable CP mixing (e.g.,
$|\alpha_\tau^{H_n}|\gtrsim40^\circ$) are concentrated at masses
within a few GeV of $125\,\text{GeV}$.
There, the two BSM states are also closest to each other, so this
is the near-degeneracy amplification of
\autoref{eq-alpha2-amplification} appearing directly in an
observable.
For the points with $|\alpha_\tau^{H_n}|\gtrsim40^\circ$, the
gluon-fusion rate is $\sigma\times\text{BR}\simeq0.1$--$1\,\text{pb}$,
a factor of 3 to 30 below the SM $h_{125}\to\tau^+\tau^-$ rate.
Since the points with $|\alpha_\tau^{H_n}|\gtrsim40^\circ$ prefer
$M_{H_n}\simeq120$--$130\,\text{GeV}$, their
$H_n\to\tau^+\tau^-$ signals lie well above the $Z$ pole and thus
avoid the large $Z\to\tau^+\tau^-$ background that limits searches
for lighter scalars.
Their proximity to $h_{125}$, however, poses a different problem:
with a $\tau^+\tau^-$ mass resolution of order 10--20\% at the LHC,
the $H_n$ and $h_{125}$ signals overlap in the reconstructed
$\tau^+\tau^-$ mass, and the decay-plane correlation of the
$125\,\text{GeV}$ peak would reflect the combined $h_{125}+H_n$
sample, as discussed in Sec.~\ref{subsec:production}.

\section{Cutoff scale and CP violation}
\label{sec:cutoff}

The results presented so far concern the low-energy phenomenology
of the inverted C2HDM.
We now ask whether the viable parameter space remains consistent up
to high scales, or whether CP violation and ultraviolet consistency
are in tension.
We quantify CP violation through the basis-independent invariants
$\text{Im}\,J_1$, $\text{Im}\,J_2$, and $\text{Im}\,J_{30}$ of
\autoref{eq-ImJ1}, \autoref{eq-ImJ2}, and \autoref{eq-ImJ30}, and
ultraviolet consistency through the cutoff scale $\Lambda_{\rm c}$
of \autoref{eq-cutoff}.
We first identify which property of the model controls
$\Lambda_{\rm c}$ and then examine how each invariant inherits that
behavior.

\begin{figure}[t]
\centering
\includegraphics[width=\textwidth]{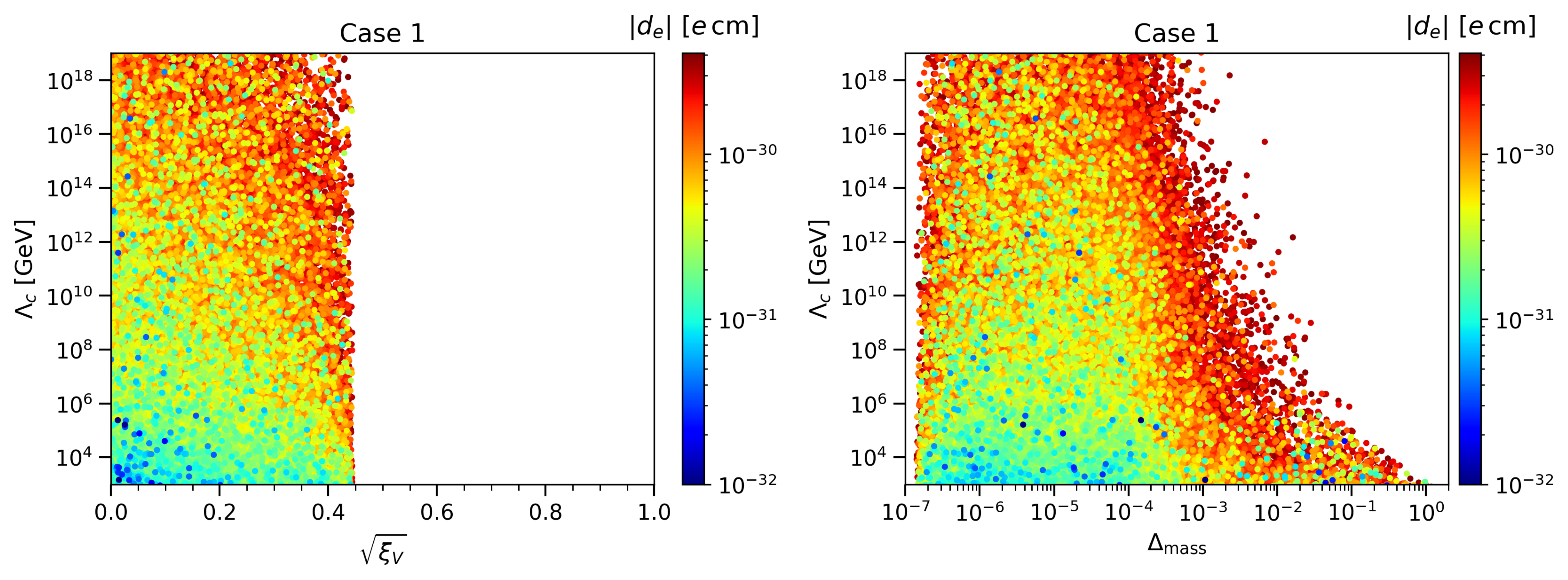}
\caption{\label{fig-cutoff-xiV-dmass}%
Cutoff scale $\Lambda_{\rm c}$ versus $\sqrt{\xiv}$ (left) and
versus $\Delta_\text{mass}$ of \autoref{eq-dmass} (right) for all
viable parameter points in Case~1.
The color denotes $|d_e|$, with smaller values plotted on top.}
\end{figure}

To identify the controlling property, we introduce the
mass-splitting factor
\beq
\label{eq-dmass}
\Delta_\text{mass} \equiv
\frac{(M_{H_2}^2-M_{H_1}^2)(M_{H_3}^2-M_{H_1}^2)
(M_{H_3}^2-M_{H_2}^2)}{v^6},
\eeq
with which $|\text{Im}\,J_2|$ factorizes as
\beq
\label{eq-ImJ2-factorized}
|\text{Im}\,J_2| = \frac{2}{\sqrt{27}}\,\sqrt{\xiv}\,\Delta_\text{mass}.
\eeq
The CP-violating strength and the mass spectrum thus enter as
independent factors, and either could control $\Lambda_{\rm c}$.
\autoref{fig-cutoff-xiV-dmass} therefore shows the cutoff scale
against each factor separately for all viable parameter points in
Case~1; Case~2 gives almost the same distributions.

The two panels show clearly which factor controls
$\Lambda_{\rm c}$.
In the left panel, the upper edge of $\Lambda_{\rm c}$ is
insensitive to $\xiv$: parameter points saturating the ceiling
$\sqrt{\xiv}\simeq0.44$ of \autoref{eq-xiV-max} still reach
$\Lambda_{\rm c}\simeq10^{18}\,\text{GeV}$, and the maximum cutoff
shows no systematic reduction over the entire range of
$\sqrt{\xiv}$.
Gauge-sector CP violation, however large, does not by itself limit
the ultraviolet validity of the model.
The right panel, by contrast, shows a sharp upper envelope: a
cutoff near the Planck scale requires
$\Delta_\text{mass}\lesssim10^{-3}$, whereas
$\Delta_\text{mass}\simeq10^{-1}$ limits the model to
$\Lambda_{\rm c}\lesssim10^{5}\,\text{GeV}$.

The mass splittings matter because $\overline{M}^2$ cancels in the mass
differences, which are therefore controlled by the quartic
couplings alone: a widely split spectrum requires large
$\lambda_i$ at the electroweak scale, which reach the
unitatiry bound after a short running.
The color coding also reveals a correlation with the electron EDM:
the smaller $|d_e|$, the lower the cutoff scale, although a few
parameter points with $|d_e|\lesssim10^{-31}\,e\,\mathrm{cm}$ still
reach very high $\Lambda_{\rm c}$.

The ultraviolet reach of the inverted C2HDM is therefore
constrained by the spectrum, not by the CP violation.
The invariants depend on both and therefore inherit a correlation
with $\Lambda_{\rm c}$, as we now show.

\begin{figure}[t]
\centering
\includegraphics[width=\textwidth]{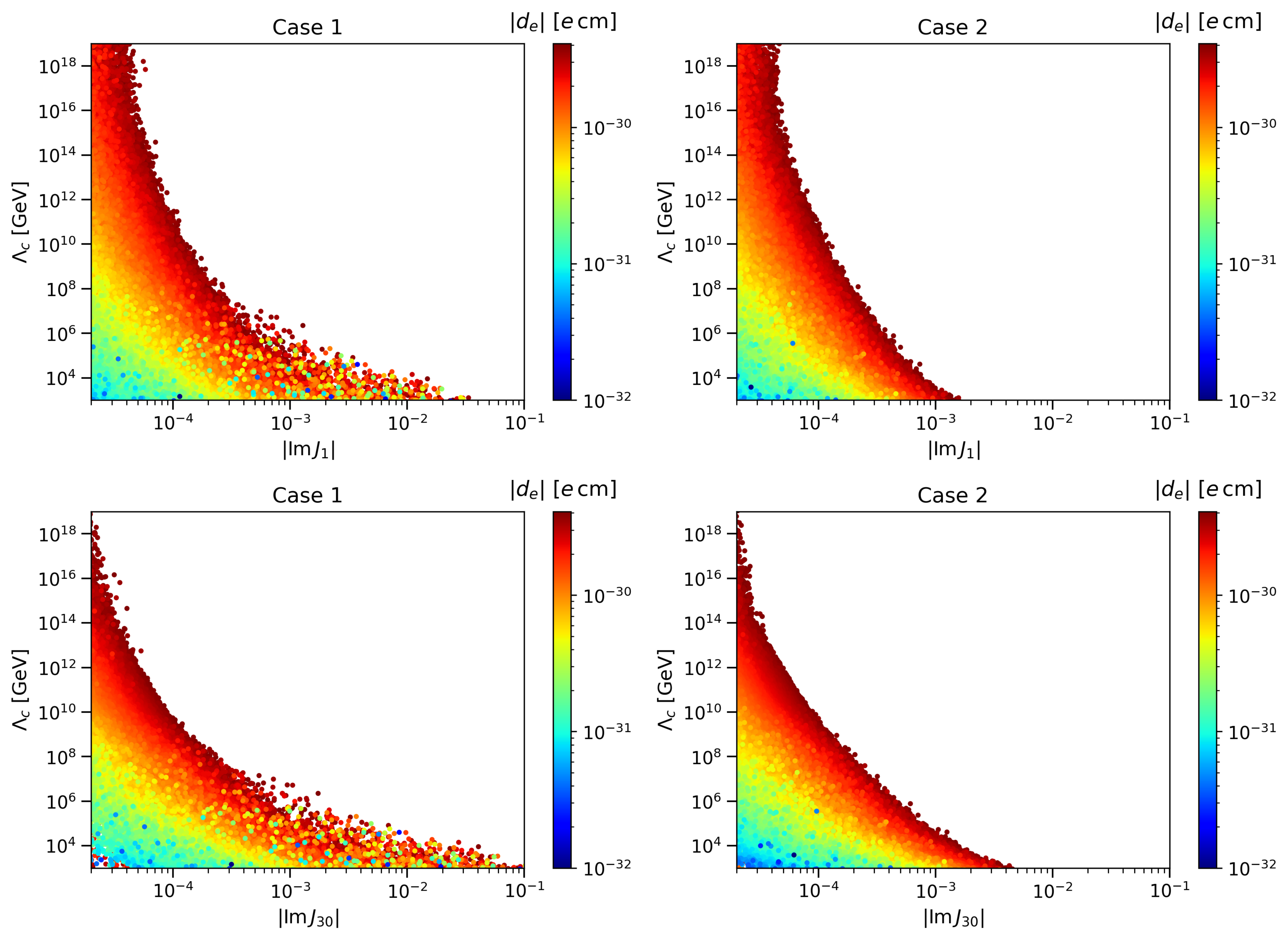}
\caption{\label{fig-cutoff-ImJ1-ImJ30}%
Cutoff scale $\Lambda_{\rm c}$ versus $|\text{Im}\,J_1|$ (upper)
and $|\text{Im}\,J_{30}|$ (lower) for all viable parameter points
in Case~1 (left) and Case~2 (right).
The color denotes $|d_e|$, with smaller values plotted on top.}
\end{figure}

\autoref{fig-cutoff-ImJ1-ImJ30} shows the cutoff scale against
$|\text{Im}\,J_1|$ and $|\text{Im}\,J_{30}|$.
The two invariants behave almost identically.
The most remarkable feature is a sharp upper envelope: the maximum
cutoff attainable at a given value of the invariant falls steeply
as the invariant grows.
At $|\text{Im}\,J_1|\simeq10^{-3}$, the cutoff is limited to
$\Lambda_{\rm c}\lesssim10^{6}\,\text{GeV}$ in Case~1 and
$\Lambda_{\rm c}\lesssim$ a few TeV in Case~2, whereas a
Planck-scale cutoff requires $|\text{Im}\,J_1|\lesssim3\times10^{-5}$
in both cases.
Similarly, at $|\text{Im}\,J_{30}|\simeq10^{-3}$, the cutoff is
limited to $\Lambda_{\rm c}\lesssim10^{6}\,\text{GeV}$ in Case~1
and $\Lambda_{\rm c}\lesssim50\,\text{TeV}$ in Case~2, whereas a
Planck-scale cutoff requires
$|\text{Im}\,J_{30}|\lesssim3\times10^{-5}$.

The envelope again originates in the mass spectrum rather than in
the CP-violating content of the invariants.
Each term of $\text{Im}\,J_1$ in \autoref{eq-ImJ1} is linear in a
mass-squared difference $M_{H_i}^2-M_{H_j}^2$, so a large
$|\text{Im}\,J_1|$ requires a split spectrum, which by
\autoref{fig-cutoff-xiV-dmass} costs cutoff.
The envelope is nonetheless sharper here than in the
$\Delta_\text{mass}$ panel of \autoref{fig-cutoff-xiV-dmass},
because $\text{Im}\,J_1$ also depends on $\overline{M}^2$ and
$\tb$.
For a given spectrum, the quartic couplings grow with both
(e.g., $\lambda_1$ contains the term
$-\overline{M}^2\tb^2/v^2$), and larger quartic couplings
accelerate the running.

The magnitudes of the invariants, however, differ sharply between
the two cases.
In Case~1, the maxima are $|\text{Im}\,J_1|\simeq3\times10^{-2}$
and $|\text{Im}\,J_{30}|\simeq10^{-1}$, whereas in Case~2
both are more than an order of magnitude smaller,
$|\text{Im}\,J_1|\simeq2\times10^{-3}$ and
$|\text{Im}\,J_{30}|\simeq5\times10^{-3}$.
Of the three invariants, $\text{Im}\,J_{30}$ reaches the largest
values.
It enters $Z^*\to H_i^*H_j^*\to(H^+H^-)(H^+H^-)$ and the
CP-violating part of the $ZH^+H^-$
vertex~\cite{Grzadkowski:2014ada}; together with the light charged
Higgs boson established in Sec.~\ref{subsec:tb-mch}, this makes
$\text{Im}\,J_{30}$ the most promising of the three for
experimental access.
This observability comes at a price set by the envelope: the
parameter points with the largest $|\text{Im}\,J_{30}|$ have the
lowest cutoff, so the most observable corner of the parameter space
is the one that requires new physics at the lowest scale.

\begin{figure}[t]
\centering
\includegraphics[width=\textwidth]{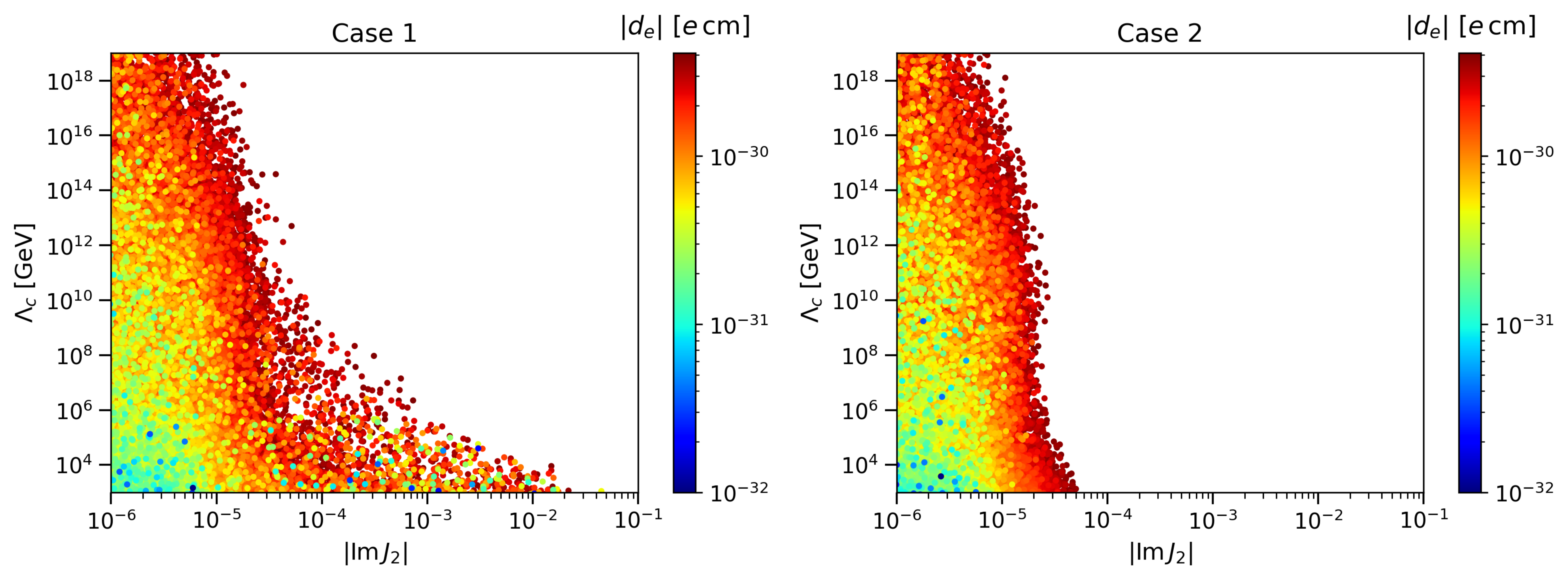}
\caption{\label{fig-cutoff-ImJ2}%
Cutoff scale $\Lambda_{\rm c}$ versus $|\text{Im}\,J_2|$ for all
viable parameter points in Case~1 (left) and Case~2 (right).
The color denotes $|d_e|$, with smaller values plotted on top.}
\end{figure}

$\text{Im}\,J_2$ behaves differently, as shown in
\autoref{fig-cutoff-ImJ2}.
Its upper envelope is markedly less sharp than for the other two
invariants, with the points spreading over several orders of
magnitude in $\Lambda_{\rm c}$ at a given $|\text{Im}\,J_2|$.
The factorization of \autoref{eq-ImJ2-factorized} accounts for
this: of its two factors, only $\Delta_\text{mass}$ correlates with
the cutoff, while $\sqrt{\xiv}$ does not, so multiplying by an
uncorrelated factor that spans several orders of magnitude smears
the envelope.
The residual anticorrelation between $\Lambda_{\rm c}$ and
$|\text{Im}\,J_2|$ is thus inherited entirely from the spectrum
and carries no CP-violating content of its own.
In Case~2, $|\text{Im}\,J_2|$ also remains more than an order of
magnitude below $|\text{Im}\,J_1|$ and $|\text{Im}\,J_{30}|$.

\autoref{fig-cutoff-ImJ1-ImJ30} and \autoref{fig-cutoff-ImJ2} show
the same correlation with the electron EDM as
\autoref{fig-cutoff-xiV-dmass}: the smaller $|d_e|$, the lower the
cutoff scale.
The implication for future experiments is direct.
Should the eEDM bound improve below $10^{-31}\,e\,\mathrm{cm}$
without a signal, most surviving parameter points in our sample
would have $\Lambda_{\rm c}\lesssim10^{8}\,\text{GeV}$.
The next generation of eEDM measurements will therefore constrain
not only the CP-violating phase but also the ultraviolet viability
of the inverted Type-I C2HDM.

Taken together, these results give a sharper answer than the
invariants alone would suggest.
The inverted Type-I C2HDM can accommodate CP violation as large as
the Higgs precision data permit, with $\xiv$ reaching  its
upper bound $\xiv \lesssim 0.197$, and remain perturbative, unitary, and stable up to the
Planck scale.
What a high cutoff forbids is the mass splitting that makes this CP
violation visible, since every basis-independent invariant vanishes
in the degenerate limit.
Large CP violation and ultraviolet consistency are therefore
compatible in this model, but the CP violation becomes
progressively harder to observe as the cutoff rises.

\section{Conclusions}
\label{sec:conclusions}

We have studied the Type-I complex two-Higgs-doublet model (C2HDM)
in the inverted scenario, in which the observed $125\,\text{GeV}$
Higgs boson is identified with $H_2$ or $H_3$ under the mass
ordering $M_{H_1}<M_{H_2}<M_{H_3}$, referred to as Case~1 and
Case~2, respectively.
Using \code{ScannerS~v2.0.2} interfaced with \code{HiggsTools}, we
obtained the parameter points that satisfy the theoretical,
electroweak, flavor, and Higgs collider constraints, as well as the
bound on the electron electric dipole moment (eEDM).

The eEDM is the most restrictive single constraint.
Individual two-loop contributions reach several times
$10^{-29}\,e\,\mathrm{cm}$, an order of magnitude above the JILA
bound, so the viable points require substantial cancellation among
them: they lie in a narrow band along $d_e^{(1)}=-d_e^{(2)}$, where
$d_e^{(1)}$ collects the charged-Higgs, kite, and fermion-loop
Barr--Zee terms and $d_e^{(2)}$ the $W$ and $H^\pm W^\mp$ terms.
The kite diagrams are an essential part of this cancellation.
The lower envelope of the total $|d_e|$ falls with the departure
from Higgs alignment, $\delta_{H\text{-align}}$, from
$\mathcal{O}(10^{-30})\,e\,\mathrm{cm}$ at
$\delta_{H\text{-align}}\simeq5\times10^{-2}$ to
$\mathcal{O}(10^{-32})\,e\,\mathrm{cm}$ at the largest misalignment
allowed in our scan.

CP violation in the gauge sector, quantified by $\xiv$, is bounded
by Higgs alignment alone,
$\xiv\le27(1-\delta_{H\text{-align}}^2)\delta_{H\text{-align}}^4/4$.
With the current Higgs precision data, this gives the ceiling
$\xiv\lesssim0.197$; conversely, $\xiv>0.1$ requires
$c^2(h_{125}VV)<0.87$.
The condition $\xiv>0.1$ compresses the entire BSM spectrum around
the observed $125\,\text{GeV}$ state, placing both neutral BSM
scalars and the charged Higgs boson below about $185\,\text{GeV}$,
and drives the two neutral BSM scalars toward an equal sharing of
the available gauge coupling,
$|c(H_\text{light}VV)|\simeq|c(H_\text{heavy}VV)|\simeq0.31$.
In the Yukawa sector, the CP-mixing angle of $h_{125}$ is confined
to $|\alpha_f^{h_{125}}|\lesssim8^\circ$, far below current
sensitivity, whereas the BSM scalars can retain large CP mixing.
In Case~2, the maximal mixing survives even very close to the alignment
limit, because the nearly degenerate BSM pair amplifies a small
$\operatorname{Im}\lambda_5$ into a large scalar--pseudoscalar
mixing angle.
For near-maximal Yukawa CP mixing, the Yukawa coupling strengths
$\kappa_f^{H_\text{light}}$ and $\kappa_f^{H_\text{heavy}}$ reach
at most about $0.3$ and $0.4$, respectively.

The implication for collider phenomenology at the HL-LHC is
immediate.
With the entire BSM scalar sector below about $185\,\text{GeV}$, we
identify gluon fusion and vector boson fusion followed by
$H_n\to\tau^+\tau^-$ as the most promising probe of CP violation in
the Yukawa sector, since the $\tau$ decay-plane correlation is
sensitive to $\alpha_\tau^{H_n}$, whereas the $t\bar tH_n$ rate is
too small to measure $\alpha_t^{H_n}$ over most of the parameter
space.
The points with $|\alpha_\tau^{H_n}|\gtrsim40^\circ$ carry
$\sigma\times\text{BR}$ up to $1\,\text{pb}$, but their $H_n$
masses lie within a few GeV of $125\,\text{GeV}$, so that the
$H_n$ and $h_{125}$ signals overlap in the reconstructed
$\tau^+\tau^-$ mass.
The decay-plane correlation of the $125\,\text{GeV}$ peak would then
reflect the combined $h_{125}+H_n$ sample, whose quantitative study
we leave for future work.

Turning to ultraviolet consistency, we find that the two-loop cutoff
scale $\Lambda_{\rm c}$ is insensitive to $\xiv$: parameter points
saturating the $\xiv$ ceiling still reach the Planck scale.
What limits the cutoff is the mass spectrum, through the splitting
factor $\Delta_\text{mass}=(M_{H_2}^2-M_{H_1}^2)(M_{H_3}^2-M_{H_1}^2)
(M_{H_3}^2-M_{H_2}^2)/v^6$; for example, a Planck-scale cutoff
requires $\Delta_\text{mass}\lesssim10^{-3}$.
The basis-independent invariants $\operatorname{Im}J_{1,2,30}$ are
anticorrelated with the cutoff: the larger the invariant, the lower
the maximum attainable $\Lambda_{\rm c}$.
Of the three, $\operatorname{Im}J_{30}$ attains the largest values
and is the most accessible experimentally, yet its largest values
occur at the lowest cutoffs.
The cutoff also correlates with the eEDM: should the bound improve
below $10^{-31}\,e\,\mathrm{cm}$ without a signal, most surviving
points in our sample would have
$\Lambda_{\rm c}\lesssim10^{8}\,\text{GeV}$.
A high cutoff is thus compatible with maximal $\xiv$, but not with
large $\operatorname{Im}J_1$ or $\operatorname{Im}J_{30}$:
ultraviolet consistency and observable CP violation constrain the
model from complementary directions.

These results make the inverted Type-I C2HDM a tightly interlocked
system.
In our scan, the departure from Higgs alignment that permits
$\xiv>0.1$ is also correlated with the size of the eEDM.
Sharper Higgs precision data and next-generation eEDM experiments
therefore probe the same parameter region in complementary ways:
through the gauge couplings of $h_{125}$ and through
CP-violating loop effects, respectively.
The eEDM is further correlated with $\Lambda_{\rm c}$, through the
mass splittings rather than through $\xiv$, so a low-energy
measurement constrains even the ultraviolet validity of the model.
Together with collider probes of the BSM Higgs bosons at the
HL-LHC, these handles test the model from several sides.

\section*{Acknowledgments}
The work of D.K. is supported by National Institute for Mathematical Sciences (NIMS) grant funded by the Korea government (MSIT) (No.~B26810000).
The work of S.P and J.S. are supported by the National Research
Foundation of Korea grant unded by the Korea government (MSIT), Grant No.~RS-2026-25588929.

\bibliographystyle{apsrev}
\bibliography{Inverted-C2HDM}

\end{document}